%% file: example_paper.tex
\documentclass{article}

\usepackage{microtype}
\usepackage{graphicx}
\usepackage{subfigure}
\usepackage{booktabs}
\usepackage{amsmath}
\usepackage{amssymb}
\usepackage{graphicx}
\usepackage{natbib}
\usepackage{tabularx}
\usepackage{xcolor}

\usepackage{hyperref}
\usepackage{xspace}

\usepackage[accepted]{mlsys2025}
\makeatletter
\renewcommand{\Notice@String}{Preprint.}
\makeatother

\mlsystitlerunning{H-OPT}

\begin{document}

\twocolumn[
  \mlsystitle{H-OPT: Drafting Beyond Verification for Expert Caching
    \\ in MoE Inference}

\mlsyssetsymbol{equal}{*}

\begin{mlsysauthorlist}
\mlsysauthor{Omar Basit}{purdue}
\mlsysauthor{Yunzhao Liu}{purdue}
\mlsysauthor{Z. Jonny Kong}{purdue}
\mlsysauthor{Y. Charlie Hu}{purdue}
\end{mlsysauthorlist}

\mlsysaffiliation{purdue}{Purdue University, West Lafayette, Indiana, USA}

\mlsyscorrespondingauthor{Omar Basit}{obasit@purdue.edu}

\mlsyskeywords{Machine Learning, MLSys}

\vskip 0.3in

\begin{abstract}
\input{sections/abs_v1}
\end{abstract}
]

\printAffiliationsAndNotice{}

\input{sections/intro_v1}
\input{sections/moti_idea_v1}

\input{sections/system}

\input{sections/implementation}
\input{sections/eval}

\input{sections/related}
\input{sections/conc}

\bibliography{dsnl,hopt,related_added_refs}
\bibliographystyle{mlsys2025}

\input{sections/ai_usage}

\clearpage
\appendix
\input{sections/appendix}

\end{document}

%% file: sections/abs_v1.tex
Mixture-of-experts (MoE) models can run with limited GPU memory by
offloading expert weights to host memory, but transferring missing
experts often stalls inference. Recent systems use speculative
decoding to predict and prefetch experts for target verification.
{
We present Horizon-OPT (H-OPT), which predicts future expert accesses
from drafted continuations and combines expert-selection ranks with
predicted next-use order to guide eviction.
}
Its key idea is to separate drafting depth
from verification depth: additional drafts extend the expert-access
forecast without adding target verification work. A learned routing
forecaster supports finite-horizon next-use eviction, while
asynchronous forecasting and budgeted prefetching limit runtime
overhead. Implemented in vLLM, H-OPT reduces mean time per output
token by 3.3--17.5\% relative to the fastest evaluated baseline in all
12 settings across two MoE architectures and two GPUs.
With Qwen3.5 on the A40, extending drafting from two to
six tokens while verifying only two reduces TPOT by
9.6--13.6\%.

%% file: sections/intro_v1.tex
\section{Introduction}
\label{sec:introduction}

Mixture-of-experts (MoE) architectures increase language-model capacity while activating only a small subset of parameters for each token~\citep{shazeer2017moe}. This sparsity makes expert offloading attractive for local deployments with limited GPU memory: routed expert weights reside in host memory, and the runtime transfers selected experts to the GPU while retaining a subset in an expert cache for reuse~\citep{xue2025moeinfinity,kamahori2025fiddler}. Because expert selections depend on each token and its intermediate hidden states, however, missing weights can place host-to-device transfers on the critical path of inference.

Speculative decoding can accelerate offloaded MoE inference
while providing advance information about expert demand.
A lightweight draft model proposes candidate tokens that
the target verifies together, allowing one target pass to
produce multiple output tokens~\citep{leviathan2023speculative}.
Recent systems use information from drafting to prefetch
expert weights for verification. SP-MoE predicts target
expert selections from draft-model
representations~\citep{chen2025spmoe}, while MoE-SpeQ
uses a quantized version of the target model to draft
tokens and predict which experts their verification will
require~\citep{wang2025moespeq}.

Reducing transfers also depends on which experts
remain cached for reuse. When a demanded
or prefetched expert replaces a resident, evicting
one shortly before its next use adds a transfer.
This choice becomes more consequential when concurrent
requests select different experts that compete for cache
space, as can occur even in a single user's multi-agent
workflow~\citep{anthropic2025multiagent}.

To guide eviction, the cache needs information about when
resident experts will next be required. Recency and frequency
summarize past reuse, but neither directly distinguishes an
expert needed in the next target step from one needed several
steps later. Belady's optimal replacement policy provides
a reference: given the future access sequence, it evicts the
resident whose next access lies furthest away~\citep{belady1966replacement}.
Although complete future knowledge is unavailable online,
our cache replays show that even a finite window of future
accesses can recover part of the gap between LRU and this
oracle. This finding motivates using drafted continuations
to predict expert next-use order.

Turning this opportunity into a practical benefit requires
balancing drafting depth against verification cost.
A longer drafted
continuation provides information about more distant expert
accesses, but verifying all of its tokens expands the target's
expert working set. In particular, additional tokens may
select different experts, including those needed for drafts
that are subsequently rejected, increasing computation and
transfers without necessarily producing more output tokens.
Thus, coupling a longer forecast with deeper verification
can increase cache pressure and transfer traffic,
offsetting the benefit of better eviction decisions.

Our key observation is that \emph{the amount of speculation useful for
expert caching need not match the amount useful for token
verification}. The runtime can verify a short draft prefix while
generating additional tokens solely to forecast expert accesses beyond
the upcoming verification pass. This separation extends the eviction
horizon without adding target verification work, provided that
improved retention compensates for the extra drafting cost.

We present Horizon-OPT (H-OPT), an expert-cache management
system that combines extended drafting with learned expert
forecasting and tiered next-use eviction over a finite horizon.
Target verification begins once its draft prefix is ready,
while additional drafting and forecasting continue
asynchronously. The cache manager combines expert-selection
ranks with predicted next-use order to guide retention and
budgeted prefetching, while actual target routing determines
which experts execute.

We implement H-OPT in vLLM~\citep{kwon2023vllm} and evaluate Qwen3.5~\citep{qwen2026qwen35} and Gemma4~\citep{gemma2026gemma4} on an NVIDIA A40 and an RTX 4090 across request batch sizes of one, two, and four. Against adapted expert-offloading baselines with speculative decoding, H-OPT reduces mean time per output token (TPOT) by 3.3--17.5\% relative to the fastest baseline in all 12 settings.
With Qwen3.5 on the A40, extending drafting from two to six tokens while verifying only two reduces TPOT by 9.6--13.6\%, directly demonstrating the benefit of the longer forecast.
We make three contributions:
\begin{itemize}
    \item We characterize the opportunity for finite-horizon next-use eviction under speculative MoE inference.
    \item We forecast expert accesses beyond verification to guide
      next-use eviction and budgeted prefetching.
    \item We demonstrate that H-OPT improves serving performance
      across two MoE architectures and two GPU platforms,
      and show that extending drafting beyond verification
      improves cache management enough to offset its
      additional runtime cost.
\end{itemize}

%% file: sections/moti_idea_v1.tex
\section{Motivation and Key Idea}
\label{sec:motivation}

\subsection{Expert Cache Pressure under Speculative Verification}
\label{sec:motivation-pressure}

Speculative verification processes several token positions
together, potentially requiring a larger set of experts than
ordinary autoregressive decoding.
Let a target step denote one forward pass over the scheduled requests, and let $K_v$ be the number of draft tokens submitted for verification per request. Each request contributes a base token and up to $K_v$ drafts, whose expert selections are combined at each MoE layer. This demand includes experts selected for rejected drafts, since acceptance is determined after target verification~\citep{leviathan2023speculative}.

When token rows share experts, one resident copy of the weights serves
several rows, amortizing transfers across output tokens. Different
selections instead expand the working set: with $B$ requests and a
top-$k$ router, a layer can require up to $B(K_v+1)k$ distinct
experts, bounded by its expert-pool size. Increasing verification
depth or concurrency can therefore increase cache pressure.

\subsection{The Opportunity for Finite-Horizon Next-Use Eviction}
\label{sec:motivation-oracle}

We use Belady's OPT~\citep{belady1966replacement} to quantify
the benefit of future-access information, then limit its
lookahead to measure how much a short horizon captures.

We replay expert-demand traces from Qwen3.5 speculative inference
with $K_v=2$, batch sizes of one, two, and four, and caches holding
30\% of routed expert weights. All policies use identical traces,
equal total capacity, and initially empty caches, with prefetching
disabled. Global caches share slots across layers, whereas per-layer
caches reserve slots for each layer, as in
Mixtral-Offloading~\citep{eliseev2023offloading},
preventing cross-layer eviction.

All policies, including full-future OPT, use MRU eviction during
prefill-only and mixed prefill/decode iterations and their respective
replacement rules during decode-only iterations. Prefill accesses
affect cache state but are excluded from hit-rate measurements.
At each layer of a target step, expert demand is deduplicated across
token rows and scheduled requests, including rejected drafts, and
the resulting demand set is protected during execution.
Hit rate is the share of demanded experts cached
before demand loads.

\begin{figure}[t]
    \centering
    \begin{minipage}[b]{0.48\columnwidth}
        \vspace{0pt}
        \centering
        \includegraphics[width=\linewidth]{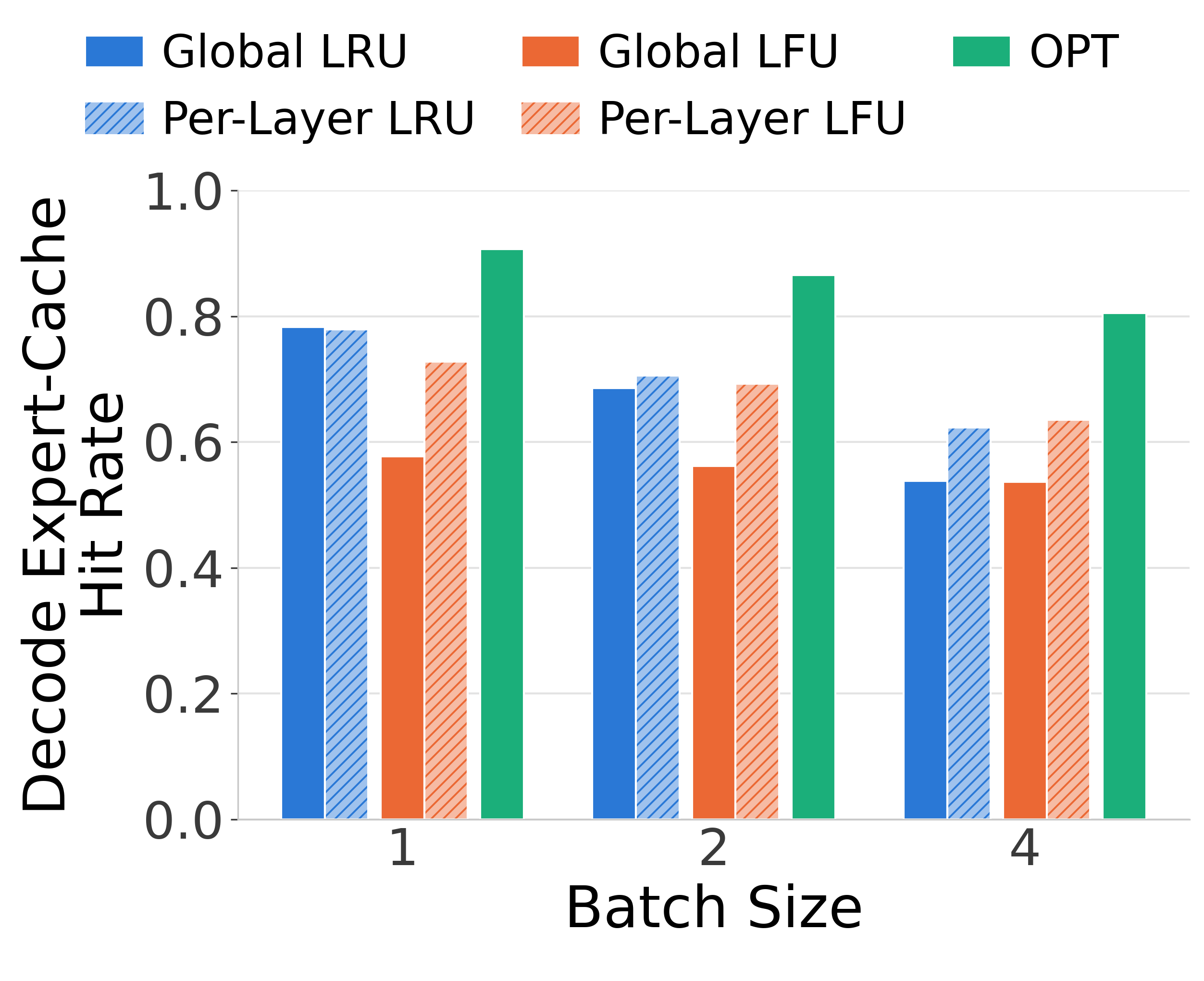}
        \vspace{-8pt}
        \caption{Decode expert-cache hit rates with global and per-layer allocation at 30\% capacity ($K_v=2$), without prefetching.}
        \label{fig:motivation-oracle}
        \vspace{-8pt}
    \end{minipage}\hfill
    \begin{minipage}[b]{0.48\columnwidth}
        \vspace{0pt}
        \centering
        \includegraphics[width=\linewidth]{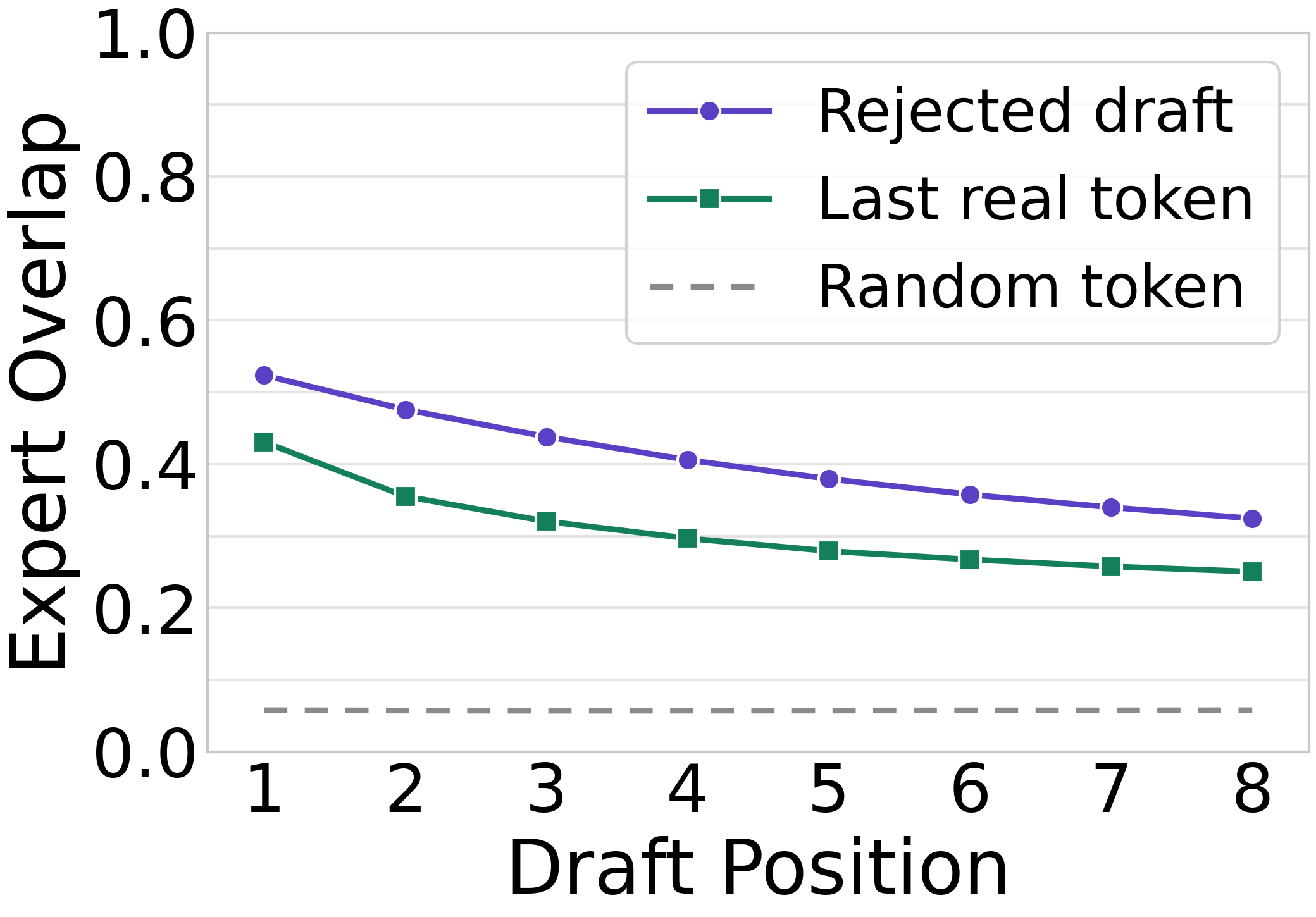}
        \vspace{-8pt}
        \caption{Expert overlap between rejected drafts and real tokens at the same position (Qwen3.5).}
        \label{fig:motivation-rejected-overlap}
        \vspace{-8pt}
    \end{minipage}
\end{figure}

{
Figure~\ref{fig:motivation-oracle} shows that 
full-future OPT exceeds the best LRU/LFU combination
by approximately 12--17 percentage points.
Both recency- and frequency-based replacement
therefore leave substantial room for improvement even when
layers have dedicated cache slots.

We next limit perfect lookahead to $H$ target steps, including
the upcoming verification pass. This finite-horizon policy,
Perfect H-OPT, uses the global cache and first evicts residents
with no visible upcoming use, in LRU order, then those with
the latest next uses. Table~\ref{tab:motivation-horizon} includes
both global and per-layer baselines. Extending $H$ from one
to three improves hit rate by 1.4, 3.8, and 8.0 percentage
points across the three batch sizes. At $H=3$, the policy
recovers approximately 20\%, 29\%, and 42\% of the hit-rate
gap between the best LRU/LFU configuration and global OPT.
A short horizon captures a meaningful,
workload-dependent share of the oracle benefit, motivating
future-access prediction.
}

\begin{table}[t]
    \centering
    \caption{Decode hit rates at 30\% cache capacity. $H$ counts target steps, including the upcoming verification pass.}
    \label{tab:motivation-horizon}
    \small
    \setlength{\tabcolsep}{4pt}
    \begin{tabular}{lccc}
        \hline
        Policy & Batch 1 & Batch 2 & Batch 4 \\
        \hline
        LRU (global) & 0.783 & 0.686 & 0.538 \\
        LRU (per-layer) & 0.779 & 0.706 & 0.623 \\
        LFU (global) & 0.577 & 0.562 & 0.537 \\
        LFU (per-layer) & 0.728 & 0.693 & 0.636 \\
        Perfect H-OPT, $H=1$ & 0.794 & 0.714 & 0.626 \\
        Perfect H-OPT, $H=2$ & 0.803 & 0.738 & 0.682 \\
        Perfect H-OPT, $H=3$ & 0.808 & 0.752 & 0.706 \\
        \hline
        OPT (global) & 0.907 & 0.865 & 0.805 \\
        \hline
    \end{tabular}
\end{table}

\input sections/moti_idea_2.3.tex

\subsection{Key Idea: Separate Drafting and Verification Depths}
\label{sec:motivation-decoupling}

These results support drafted continuations as a practical
source of future-access information: their tokens and
intermediate representations can
be used to predict target expert selections, as prior work
demonstrates for prefetching~\citep{chen2025spmoe}. For eviction,
however, useful predictions may extend beyond the upcoming
verification pass. Simply verifying a longer continuation
would expand the expert workload and could offset the benefit
of improved retention.

Our key idea is therefore to \emph{separate drafting depth
from verification depth}: generate $K_d \geq K_v$ drafts
while submitting only the first $K_v$ for verification.
Drafting depth $K_d$ controls token lookahead; drafts beyond
$K_v$ extend the expert-access forecast without adding
target verification rows. With $K_d=6$ and $K_v=2$, two drafts support token generation
and four only forecast expert demand.

The benefit of this separation depends on whether the
longer forecast improves cache decisions enough to offset
its cost. Drafted continuations can diverge from the eventual
output, and variable acceptance lengths make the timing of
future expert accesses uncertain. Nevertheless, their
predictions may still provide a useful ordering of expert
reuse. H-OPT uses this approximate ordering to guide
eviction, while overlapping additional drafting and
forecasting with target execution and limiting prefetch
traffic.

%% file: sections/moti_idea_2.3.tex
\subsection{Rejected Drafts Retain Expert Information}

The finite-lookahead results above motivate forecasting
future expert accesses, but drafted tokens may differ from
the eventual output. Does rejecting a draft also invalidate
its expert-access information? 
We examine this question by
pairing rejected drafts with the output tokens later
committed at the same absolute positions within the same
speculative-decoding runs, excluding positions beyond
the request's end.
We use the Qwen3.5 traces in
Appendix~\ref{app:forecaster-settings}.

We measure overlap as the fraction of the actual token's
eight selected experts also selected for the rejected draft,
averaged across layers and token pairs. For comparison,
we replace the rejected draft with either the last actual
token known when drafting began or a random actual token
from another request. These baselines distinguish draft information
from recent routing and expert popularity.

Figure~2 shows that rejected drafts share 52\% of the
actual output token's experts at the first draft position
and 32\% at the eighth, exceeding the last-token baseline
by 7--12 percentage points at every tested position.
Thus, a draft need not predict the correct token to
provide useful information about future expert demand.
This observation supports using drafts both within the
verification prefix and beyond it to construct a
finite-horizon forecast: even if a drafted continuation
is rejected, its expert-access predictions may still
help retain weights needed by the actual continuation.

%% file: sections/system.tex
\section{System Design}
\label{sec:hopt-design}

\begin{figure*}[tp]
    \centering
    \subfigure[System design.]{%
        \includegraphics[width=0.588\textwidth]{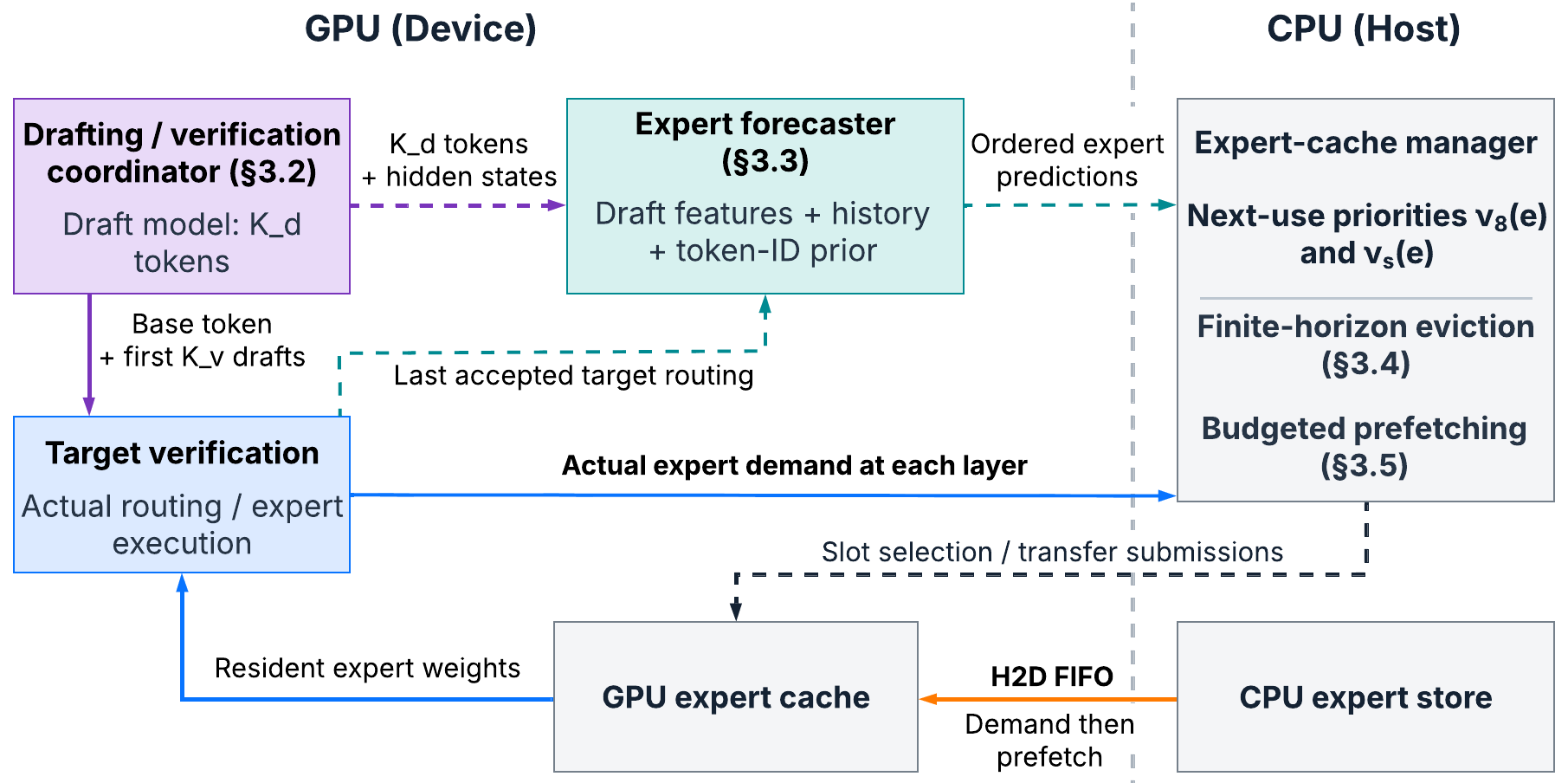}%
        \label{fig:hopt-system-design}%
    }\hfill
    \subfigure[Execution timeline.]{%
        \includegraphics[width=0.392\textwidth]{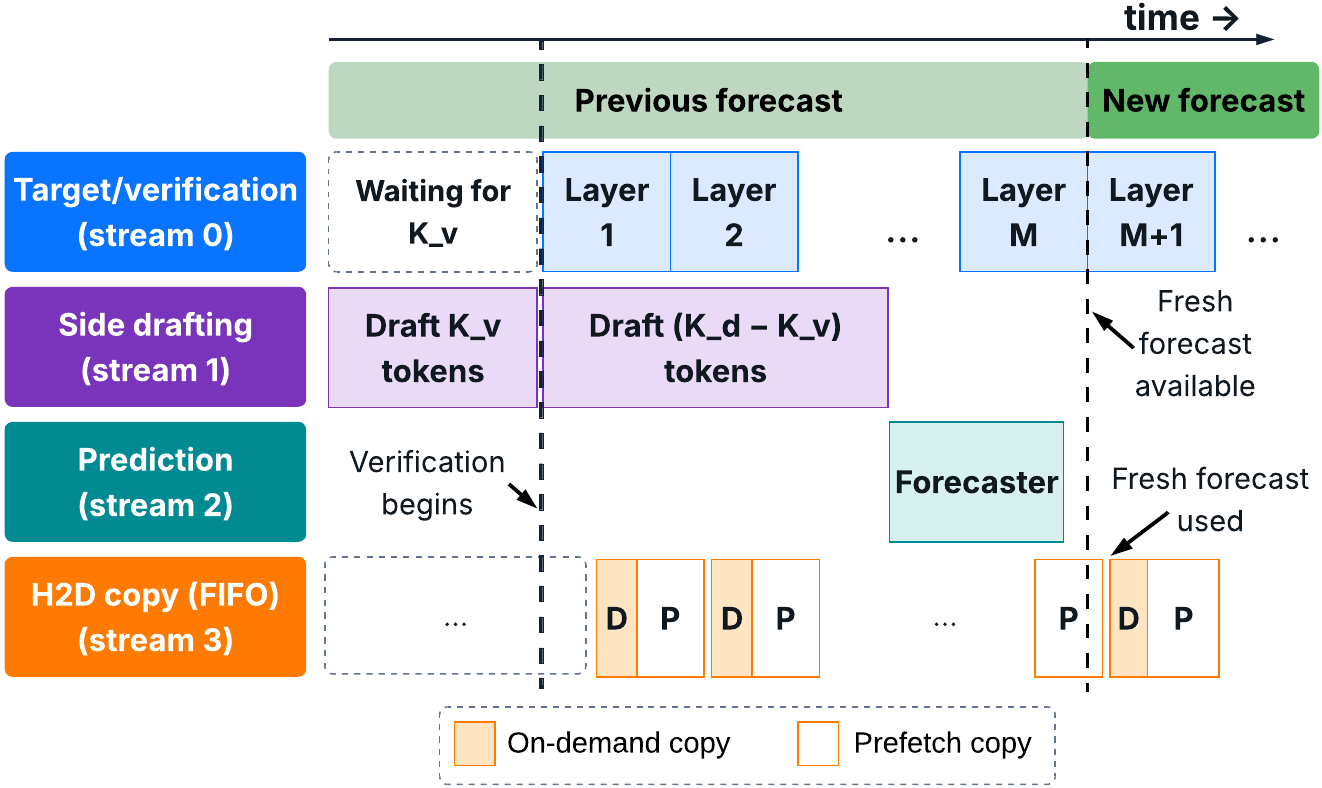}%
        \label{fig:hopt-system-timeline}%
    }
    \vspace{-4pt}
    \caption{H-OPT architecture and asynchronous execution. The forecasting path supplies predicted accesses for retention and prefetching, while target routing supplies authoritative demands. Target verification overlaps with forecast-only drafting, forecasting, and expert transfers.}
    \label{fig:hopt-system}
    \vspace{-8pt}
\end{figure*}

H-OPT comprises a drafting and verification coordinator,
a routing forecaster, and an expert-cache manager.
Figure~\ref{fig:hopt-system} shows their interaction and
the overlap between forecasting and target execution.

\input sections/system_overview

\input sections/system_coordinator_v1

\input sections/system_forecaster_v1
\input sections/system_eviction_v2
\input sections/system_prefetch_v2

%% file: sections/system_overview.tex
\subsection{Design Overview}
\label{sec:hopt-overview}

Figure~\ref{fig:hopt-system-design} shows how the three components
connect draft generation to expert-cache decisions. The
coordinator supplies a short draft prefix for target
verification and a longer continuation to the forecaster.
The forecaster
produces expert-selection scores
indexed by request, token position, and target layer. 
{
The cache manager uses these scores to rank experts and
estimate their next uses, guiding eviction and prefetching.
}

The GPU expert cache is a global pool of weight slots shared
across target layers, backed by expert weights in pinned CPU
memory. Each expert is identified by its layer and expert
index, and an expert-to-slot map allows target kernels to
locate its resident weights. Attention weights, routers,
shared experts, and the draft model remain on the GPU.
At each MoE layer, actual routing determines the distinct
experts required by the scheduled token rows. The runtime
protects required residents and loads missing weights into
slots selected by the cache manager. Forecasts therefore
guide weight placement, while target routing determines
every expert computation.

%% file: sections/system_coordinator_v1.tex
\subsection{Coordinating Drafting and Verification}
\label{sec:hopt-drafting}

Figure~\ref{fig:hopt-system-timeline} illustrates the
execution schedule. Once the first $K_v$ draft tokens
are available, the coordinator submits them for target
verification together with the base token---the correction
or bonus token produced by the preceding target pass.
Meanwhile, the drafter continues generating the remaining
$K_d-K_v$ tokens on a side stream, retaining token identities
and intermediate representations for forecasting. When the
full chain is ready, the coordinator invokes the forecaster
with these features and the request's recent target-routing
history. Target verification proceeds while the
longer continuation and its predictions are prepared.

The cache manager adopts the new forecast upon completion,
using the preceding forecast where available until then.
Because target execution may have advanced in the meantime,
the manager excludes predicted accesses whose assigned
execution points have already passed, as described in
Section~\ref{sec:hopt-eviction}. When no usable predictions
remain, eviction falls back to LRU.

%% file: sections/system_forecaster_v1.tex
\subsection{Token-Conditioned Expert Forecasting}
\label{sec:hopt-forecaster}

The forecaster predicts target expert selections at each
token position in the drafted continuation, preserving the
order needed for next-use eviction. Let
$\widehat p_{r,d,\ell,e}$ denote the score for expert $e$
in target layer $\ell$ at position $d$ of request $r$,
where $d=0$ denotes the base token and $d=1,\ldots,K_d$
denotes successive drafts. 
At each position and layer,
H-OPT retains the top 32 predictions. The first eight
match the target router's selection count; ranks 9--32
provide secondary retention signals for the cache manager
(Section~\ref{sec:hopt-eviction}). Both groups come from
the same forecaster output, whose scores need not be
calibrated probabilities.

\paragraph{Prediction inputs.}
The forecaster combines target-routing probabilities from
the request's last accepted token, the hidden state that
produced each draft token, and an empirical routing prior
indexed by token ID. Recent routing captures the request's
current expert usage, while draft features provide evidence
about the anticipated continuation. The prior summarizes
routing frequencies for the 20,000 most frequent tokens
in the training corpus; other tokens use corpus-level
routing frequencies.

\paragraph{Predictor architecture.}
Input features are projected to a common width, combined
with position embeddings, and processed by a Transformer.
Because the complete draft chain is available when
forecasting begins, bidirectional attention allows later
drafts to inform predictions for earlier positions,
including the base token. A readout and grouped residual
decoder produce the layer-expert scores. Section~\ref{sec:hopt-implementation}
summarizes the implementation, with predictor dimensions
and training settings in Appendix~\ref{app:forecaster-settings}.

\paragraph{Training supervision.}
During offline collection, we generate eight draft tokens
and run the target over the full continuation to record
expert-routing labels at every position. 
{The accepted
draft prefix and the target's correction or bonus token
advance the continuing sequence; the rejected drafts
are discarded, while routing
labels for all nine executed rows remain in the trace.}
This procedure supplies labels beyond the shorter
verification window used online, including expert selections
along drafted continuations that would not be accepted.

%% file: sections/system_eviction_v2.tex
\subsection{Tiered Next-Use Eviction}
\label{sec:hopt-eviction}

The forecaster's top-8 predictions may omit experts that
the target will select. H-OPT therefore retains ranks
9--32 as secondary evidence of future demand, giving
these experts priority over residents with no predicted
use. Within the top-8 tier, eviction follows predicted
next-use order.

\paragraph{Constructing the access horizon.}
Each verification pass processes the base token and $K_v$
drafts together. H-OPT therefore assigns token position $d$
to the target-step offset
\begin{equation}
    j(d)=\left\lfloor\frac{d}{K_v+1}\right\rfloor.
    \label{eq:hopt-step}
\end{equation}
An $H$-step horizon covers offsets $j=0,\ldots,H-1$,
starting with the upcoming verification pass.
For example, with $K_v=2$, positions $0$--$2$ map to the
upcoming step, positions $3$--$5$ to the next, and position
$6$ to the following step. This alignment assumes full
acceptance of preceding prefixes and approximates future
progress when acceptance lengths vary.

Within each step, predicted accesses are ordered by target
layer. Let $s_r$ denote the target step assigned to request
$r$'s forecast base token. For a target with $L$ MoE layers,
an access at layer $\ell\in\{0,\ldots,L-1\}$ is assigned
logical time
\begin{equation}
    \tau_{r,d,\ell}=L\bigl(s_r+j(d)\bigr)+\ell.
    \label{eq:hopt-access-time}
\end{equation}
These logical times express access order rather than
wall-clock time.

\paragraph{Merging predictions.}
H-OPT merges predictions across requests and token
positions assigned to the same logical access time $\tau$.
At each layer, this includes the base token and $K_v$
drafts assigned to a verification pass.
The combined \emph{top-8 group} is the union of their
top-8 predictions and may contain more than eight experts.
The \emph{secondary group} contains experts predicted at
ranks 9--32 but absent from the combined top-8 group;
each retains its best (lowest) rank among the merged
predictions. These groups are defined separately for
each target step and layer.

\paragraph{Assigning tiers to resident experts.}
A resident's \emph{eviction tier} is determined by the group
of its earliest unexpired predicted access across the
horizon. Let $\nu_8(e)$ and $\nu_s(e)$ be expert $e$'s
earliest unexpired top-8 and secondary access times,
respectively, or $\infty$ if absent. The resident is
\emph{top-8} if $\nu_8(e)\leq\nu_s(e)$ and
$\nu_8(e)<\infty$; \emph{secondary} if
$\nu_s(e)<\nu_8(e)$; and \emph{unforecast} if both
times are $\infty$. For a secondary resident, $c(e)$
is its retained rank at time $\nu_s(e)$.
Thus, an expert with an earlier secondary prediction
belongs to the secondary tier even if a later prediction
places it in a top-8 group.

\paragraph{Loading demanded experts and selecting victims.}
At each MoE layer, actual routing determines the required
expert set $D$. The cache manager pins resident experts
in $D$ and uses free slots for loading missing weights. When no
free slot remains, it selects unpinned victims in this order:
\begin{enumerate}
    \item Unforecast residents, in LRU order.
    \item Secondary residents, worst rank (largest $c(e)$)
          first, breaking rank ties by LRU.
    \item Top-8 residents, farthest predicted use
          (largest $\nu_8(e)$) first, breaking ties by expert ID.
\end{enumerate}
Newly loaded demand experts are also pinned, and all demand
pins remain in force until the layer's expert computation
completes. When no unexpired predictions remain, all
residents are unforecast and selection reduces to LRU.

\paragraph{Updating priorities.}
Predictions in both groups expire once their assigned
layer and step have passed, whether or not the experts
were actually selected. The manager updates $\nu_8(e)$
and $\nu_s(e)$ accordingly and recomputes each resident's
tier and secondary rank. A newly completed forecast
replaces the preceding forecast for its request, excluding
accesses whose assigned execution points have already passed.

Only actual demand updates recency; prefetch admission
does not make an expert more recent. An unused prefetched
expert therefore receives no demand-recency advantage
when its predicted uses expire.

%% file: sections/system_prefetch_v2.tex
\subsection{Budgeted Expert Prefetching}
\label{sec:hopt-prefetch}

After submitting a layer's demand loads, H-OPT prefetches
selected nonresident experts to overlap transfers with
target computation. Demand and prefetch copies share a
FIFO transfer stream, with each prefetch batch queued
behind the current layer's demand loads. Although this
ordering protects already-submitted demand transfers,
unfinished prefetches can delay demand loads from subsequent
layers. H-OPT therefore restricts both which residents
prefetching may replace and how many transfers it submits.

\paragraph{Selecting candidates.}
Prefetching candidates are nonresident experts appearing in at least
one unexpired top-8 group. H-OPT considers them in increasing
order of $\nu_8(e)$, their earliest predicted top-8 access
time.

\paragraph{Selecting eviction victims.}
For each prefetching candidate, the manager uses a free slot
if available; otherwise, it selects a victim using the
tier priorities in Section~\ref{sec:hopt-eviction}, subject
to an additional eligibility condition: a forecasted
resident's next access in its assigned tier must fall
in a strictly later target step than the candidate's
next top-8 access. A later layer within the same step
does not qualify. Unforecast residents remain eligible,
and current demand pins remain protected.

\paragraph{Transfer allowance.}
After layer $\ell$'s demand-copy batch, H-OPT allows at
most $b_\ell$ expert prefetches:
\begin{equation}
    b_\ell=
    \left\lfloor
    \frac{s\widehat W_\ell}{\widehat c}
    \right\rfloor,
    \label{eq:hopt-budget}
\end{equation}
where $\widehat W_\ell$ estimates the available transfer
window, $\widehat c$ is the measured copy time per expert,
and $s$ is a safety factor. The window estimate uses a
moving average of consecutive layer-entry intervals after
subtracting estimated demand-copy time; the final layer's
interval includes work before the next target step.
Copy cost is sampled from live demand transfers.
Prefetching stops when the allowance is exhausted,
no candidates remain, or no free slot or eligible victim
is available.

H-OPT also skips prefetching when the estimated transfer
savings do not cover host planning time that cannot be
overlapped. Periodic trial prefetches refresh these
estimates so that prefetching can resume when beneficial.

\paragraph{Overrun feedback.}
When each layer's routing is known, H-OPT checks whether
the preceding prefetch batch has completed. If it remains
unfinished, the manager suppresses new prefetches and
multiplicatively reduces $s$; otherwise, it increases $s$
additively. This feedback adjusts the allowance to observed
transfer overlap.
Appendix~\ref{app:prefetch-controller} provides the controller
initialization, update rules, and timing estimates.

%% file: sections/implementation.tex
\section{Implementation}
\label{sec:hopt-implementation}

We implement H-OPT in a fork of vLLM's v1 engine~\citep{vllm_github,kwon2023vllm}.

\paragraph{Models and expert memory.}
We use Qwen3.5~\citep{qwen2026qwen35} as the primary model and Gemma4~\citep{gemma2026gemma4} to evaluate a second architecture. Table~\ref{tab:hopt-models} summarizes their configurations. Only routed expert weights are offloaded; Qwen3.5's MTP layer and Gemma4's complete drafter remain on the GPU.

\begin{table}[t]
 \centering
 \small
 \setlength{\tabcolsep}{3pt}
 \caption{Model configurations.}
 \label{tab:hopt-models}
 \begin{tabularx}{\columnwidth}{@{}>{\raggedright\arraybackslash}p{0.34\columnwidth}>{\raggedright\arraybackslash}X>{\raggedright\arraybackslash}X@{}}
  \toprule
  Property & \shortstack[l]{Qwen3.5\\35B-A3B} & \shortstack[l]{Gemma4\\26B-A4B-it} \\
  \midrule
  MoE layers & 40 & 30 \\
  Experts/layer; top-$k$ & 256; 8 & 128; 8 \\
  Routed expert size & 6.0\,MiB & 11.3\,MiB \\
  Routed weights & 60\,GiB & 42.5\,GiB \\
  Drafter & Integrated MTP layer & Separate assistant reading target KV cache \\
  \bottomrule
 \end{tabularx}
\end{table}

\paragraph{Forecaster.}
Both forecasters use a four-layer Transformer with a common hidden width of 1,024, giving 88.7M parameters for Qwen3.5 and 65.8M for Gemma4. We collect model-specific routing traces for 8,518 Qwen3.5 requests and 8,607 Gemma4 requests using prompts sampled from Python Code Instructions 18k Alpaca~\citep{iamtarun_python_code_instructions}, ShareGPT~\citep{sharegpt}, and WildChat~\citep{zhao2024wildchat}. Appendix~\ref{app:forecaster-settings} reports the architecture dimensions, data splits, and shared training recipe.

\paragraph{Prefetch control.}
We use the same default prefetch-controller settings
for both models on the A40 and RTX 4090, including
the safety-factor updates and timing averages detailed
in Appendix~\ref{app:prefetch-controller}

\paragraph{Prefill cache management.}
During prefill-only iterations and mixed iterations containing both prefill and decode work, H-OPT uses most-recently-used (MRU) eviction to limit disruption of the cache contents used by decoding. Next-use eviction applies to decode-only iterations.

%% file: sections/eval.tex
\section{Evaluation}
\label{sec:eval}

We first describe the experimental setup and evaluate H-OPT as a
complete serving system.
We then examine the effects of
drafting and verification depth, retention benefits without
prefetching, and forecast quality relative to perfect
lookahead. Finally, we analyze runtime costs and prefetching
benefits, and assess H-OPT across cache capacities.

\input sections/eval_setup_v1

\input sections/eval_end2end_v1

\input sections/eval_sweep_v2

\input sections/eval_nextuse_v1

\input sections/eval_forecast_v2

\input sections/eval_runtimecost_v2

\input sections/eval_sensitivity_v1

%% file: sections/eval_setup_v1.tex
\subsection{Experimental Setup}
\label{sec:eval-setup}

\paragraph{Hardware and serving configuration.}
We evaluate the two models described in
Section~\ref{sec:hopt-implementation} on an NVIDIA A40
(48\,GB) and an RTX 4090 (24\,GB), both using PCIe
4.0~$\times$16. All experiments use a single GPU and BF16
weights. Unless otherwise stated, the A40 caches 30\% of
routed expert weights: 18\,GiB for Qwen3.5 and approximately
12.8\,GiB for Gemma4. The RTX 4090 caches 15\%, corresponding
to 9.0 and approximately 6.4\,GiB, respectively. The A40
batch-size and cache-capacity sweeps use a fixed 4\,GiB
KV cache. These sweeps disable prefix caching, vLLM's
asynchronous scheduling, and thinking mode.
H-OPT uses $K_d=6$ and $K_v=2$ by default, with both depths
examined in Section~\ref{sec:eval-depth}.

\paragraph{Workloads.}
The batch-size and cache-capacity sweeps use 50 prompts
sampled from the three datasets used for forecaster training
(Section~\ref{sec:hopt-implementation}), excluding all previously
collected prompts. We use greedy decoding and exclude
warm-up requests from reported measurements.

\paragraph{Baselines.}
We compare H-OPT with three adapted expert-offloading
systems, denoted by ``+''. We adapt them to (1) support the
same speculative-verification workload and (2) strengthen
their prediction and transfer scheduling while preserving
their decode eviction policies. This ensures that the
comparison does not rely on limitations of their original
predictors or prefetch scheduling:
Appendix~\ref{app:baseline-adaptations} shows that replacing the predictors improves
expert-prediction recall, while replacing the prefetching
schemes reduces baseline TPOT.
All systems use the same model, GPU, expert-cache capacity,
and requests, and verify two drafts per target step.

\begin{itemize}
\item \textbf{Mixtral-Offloading+}~\citep{eliseev2023offloading}
  retains per-layer LRU eviction and next-layer prefetching.
  We apply its next-layer router prediction separately
  to the base token and each verification draft.

\item \textbf{MoE-Infinity+}~\citep{xue2025moeinfinity}
  retains activation-aware prefetch selection and eviction,
  replacing historical activation-matrix matching with
  a learned predictor.

\item \textbf{FineMoE+}~\citep{yu2026finemoe}
  retains expert-map-based prefetch selection and its
  eviction policy, replacing semantic and trajectory
  search with a learned predictor and removing
  demand-miss pauses.
\end{itemize}

All three baselines use H-OPT's prefetch budget.

The learned predictors in MoE-Infinity+ and FineMoE+
retain baseline-specific inputs and predict expert demand
for the base token, reusing these predictions for both
verification drafts. Neither consumes drafted continuations.

During prefill-only and mixed prefill/decode iterations,
H-OPT and Mixtral-Offloading+ use MRU eviction; the other
baselines retain their original prefill policies.

\paragraph{Metrics.}
We report mean per-request time to first token (TTFT) and
time per output token (TPOT). Expert-cache hit rate is the
fraction of decode demand lookups that find the required
expert already resident on the GPU. Each lookup counts one
distinct expert per target layer and target step,
deduplicated across scheduled token rows and including
experts selected for rejected drafts.
Experts prefetched before demand count as hits; hit rates
cover decode-only iterations.

%% file: sections/eval_end2end_v1.tex
\begin{figure*}[t]
  \centering
  \includegraphics[width=\textwidth]{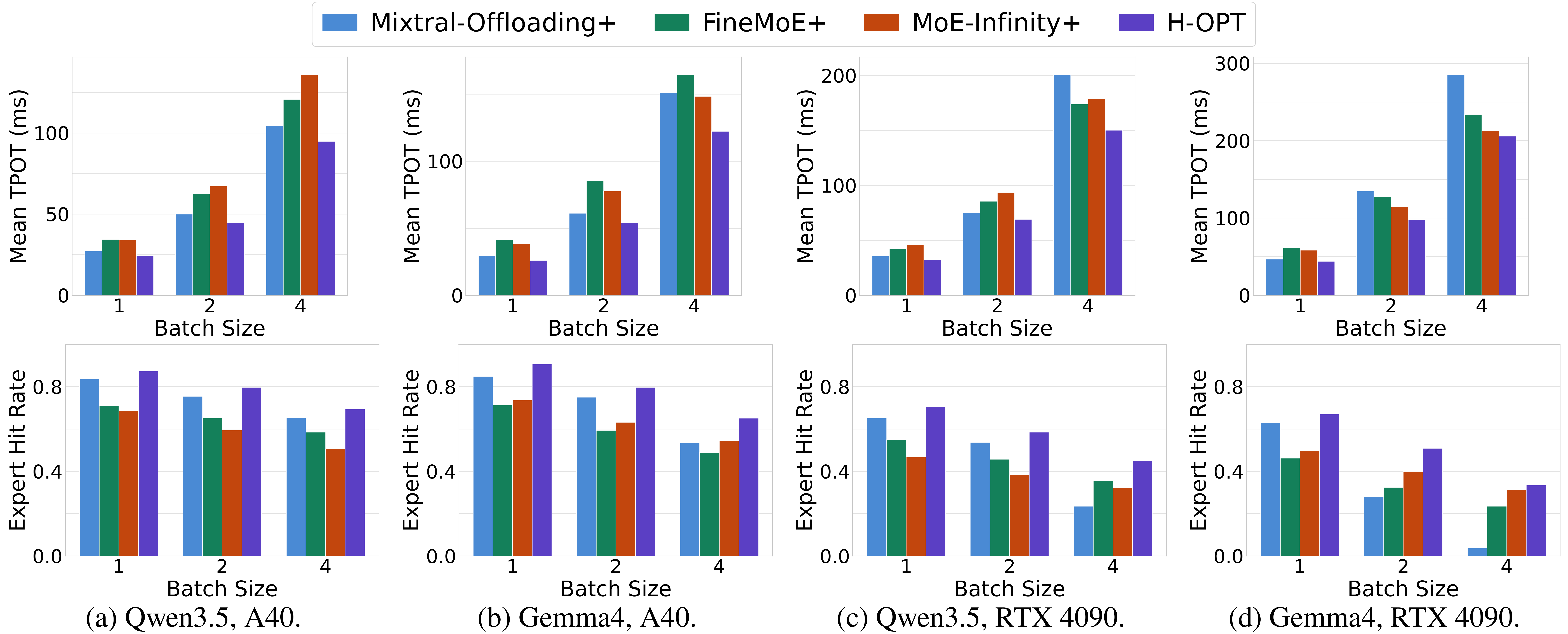}
  \vspace{-12pt}
  \caption{End-to-end serving performance at batch sizes 1, 2, and 4: mean TPOT (top, ms) and expert hit rate (bottom). The A40 caches 30\% of routed experts and the RTX 4090 caches 15\%.}
  \label{fig:hopt-serving-performance}
  \vspace{-8pt}
\end{figure*}

\subsection{End-to-End Serving Performance}
\label{sec:eval-end-to-end}

Figure~\ref{fig:hopt-serving-performance}
compares mean TPOT and expert-cache hit rate at batch sizes 1, 2,
and 4 across both models and GPUs (12 settings). These experiments
evaluate the complete systems, including drafting,
prediction, eviction, and prefetching. TPOT reductions use
each setting's fastest baseline.

\paragraph{Serving latency.}
H-OPT achieves the lowest mean TPOT in all 12
settings, reducing it by 3.3--17.5\%. For Qwen3.5, the
reductions at batch sizes 1, 2, and 4 are 11.1\%,
10.9\%, and 9.3\% on the A40, and 9.6\%, 7.9\%,
and 13.7\% on the RTX 4090. For Gemma4, the corresponding
reductions are 11.6\%, 11.7\%, and 17.5\% on the A40,
and 5.9\%, 14.5\%, and 3.3\% on the RTX 4090.
The benefits extend across both models and GPUs,
although their magnitude depends on workload and cache capacity.

\paragraph{Expert-cache hit rate.}
H-OPT achieves the highest hit rate in all 12 settings,
exceeding the strongest baseline hit rate by
2.3--10.9 percentage points. Across the four model/GPU
configurations, the margins range from 3.8--5.8 points
at batch size 1, 4.3--10.9 points at batch size 2, and
2.3--10.7 points at batch size 4.
Hit-rate gains accompany lower TPOT in all settings,
indicating that cache-management benefits offset
drafting and forecasting costs.

\paragraph{Time to first token.}
H-OPT also achieves the lowest mean TTFT in 11 of
12 settings, reducing it by up to 5.7\% relative to the
fastest baseline. The exception is Qwen3.5 on the A40
at batch size 2, where TTFT is 3.8\% higher.
We focus on TPOT because decoding dominates request latency.

%% file: sections/eval_sweep_v2.tex
\subsection{Effects of Drafting and Verification Depth}
\label{sec:eval-depth}

\begin{figure*}[t]
  \centering
  \begin{minipage}[t]{0.24\textwidth}
    \vspace{0pt}
    \centering
    \includegraphics[width=\linewidth]{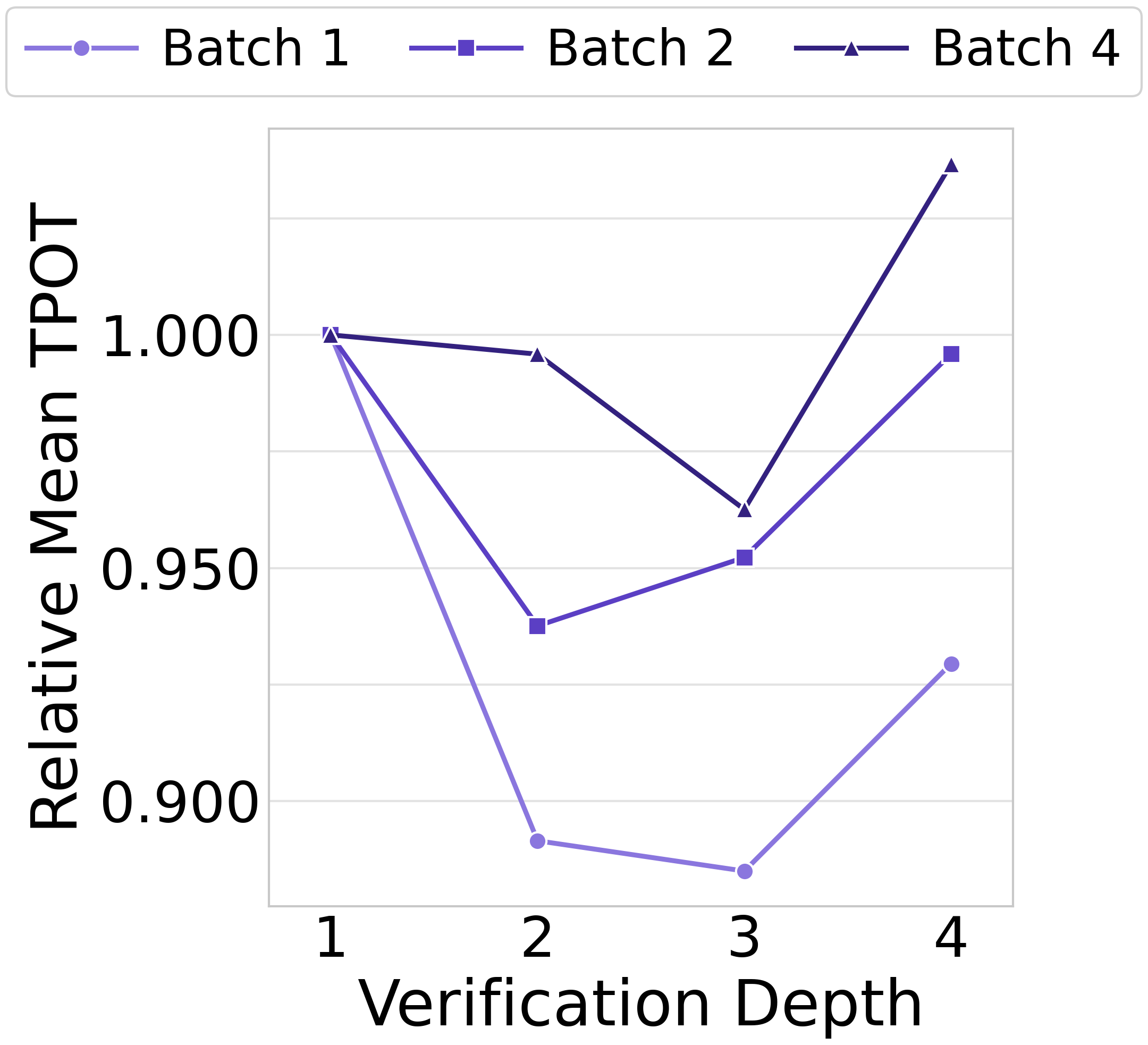}
    \vspace{-8pt}
    \caption{Verification sweep ($K_d$=$K_v$=$1$--$4$): mean TPOT relative to depth 1. Qwen3.5 on the A40, 30\% expert cache.}
    \label{fig:hopt-verification-depth-sweep}
    \vspace{-8pt}
  \end{minipage}\hfill
  \begin{minipage}[t]{0.24\textwidth}
    \vspace{0pt}
    \centering
    \includegraphics[width=\linewidth]{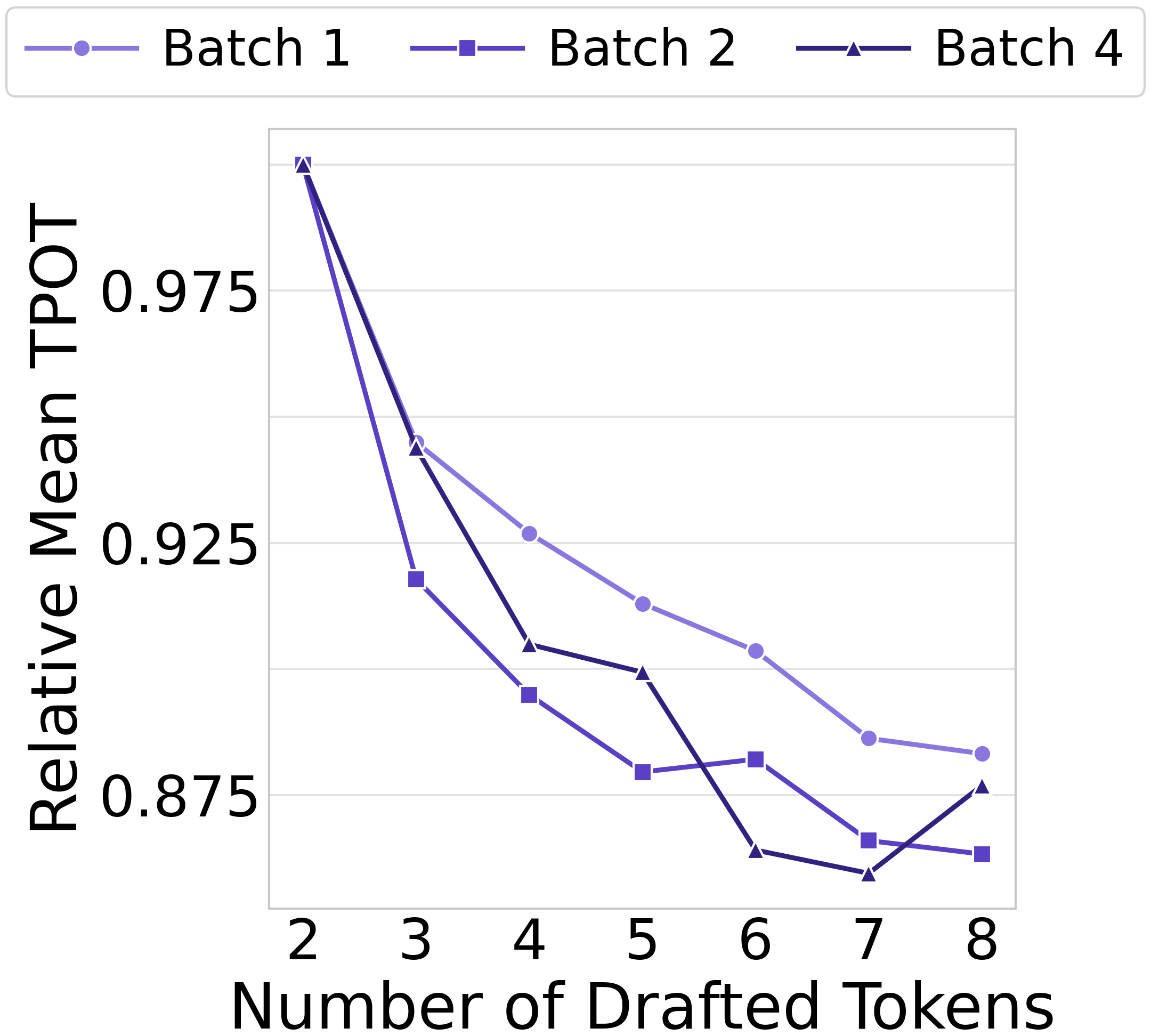}
    \vspace{-8pt}
    \caption{H-OPT drafting sweep ($K_d$=$2$--$8$, $K_v$=$2$): mean TPOT relative to $K_d=2$. Qwen3.5 on the A40, 30\% expert cache.}
    \label{fig:hopt-depth-sweep}
    \vspace{-8pt}
  \end{minipage}\hfill
  \begin{minipage}[t]{0.24\textwidth}
    \vspace{0pt}
    \centering
    \includegraphics[width=\linewidth]{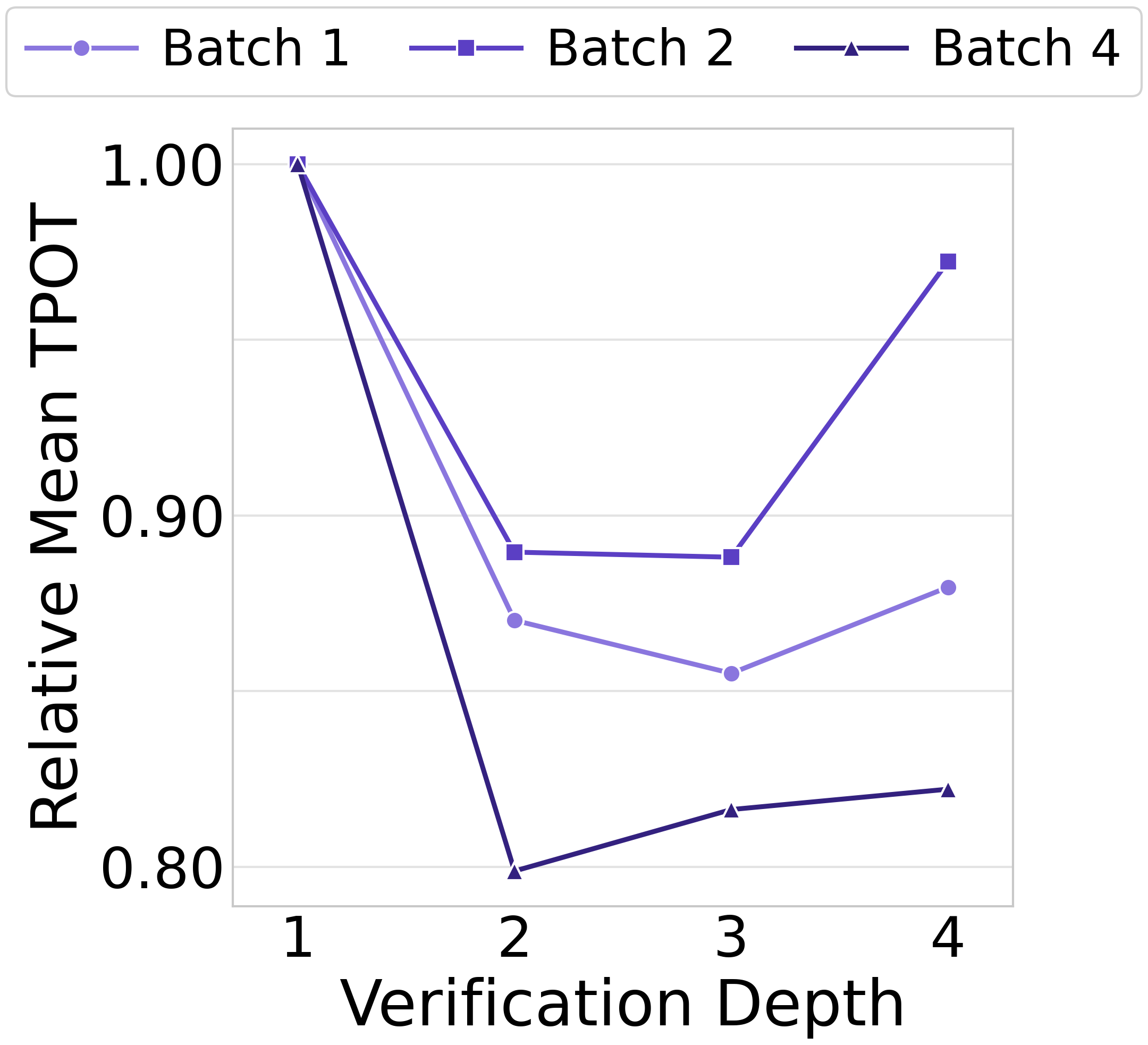}
    \vspace{-8pt}
    \caption{Gemma4 verification sweep ($K_d$=$K_v$=$1$--$4$): mean TPOT relative to depth 1. A40, 30\% expert cache.}
    \label{fig:hopt-gemma-verification-depth-sweep}
    \vspace{-8pt}
  \end{minipage}\hfill
  \begin{minipage}[t]{0.24\textwidth}
    \vspace{0pt}
    \centering
    \includegraphics[width=\linewidth]{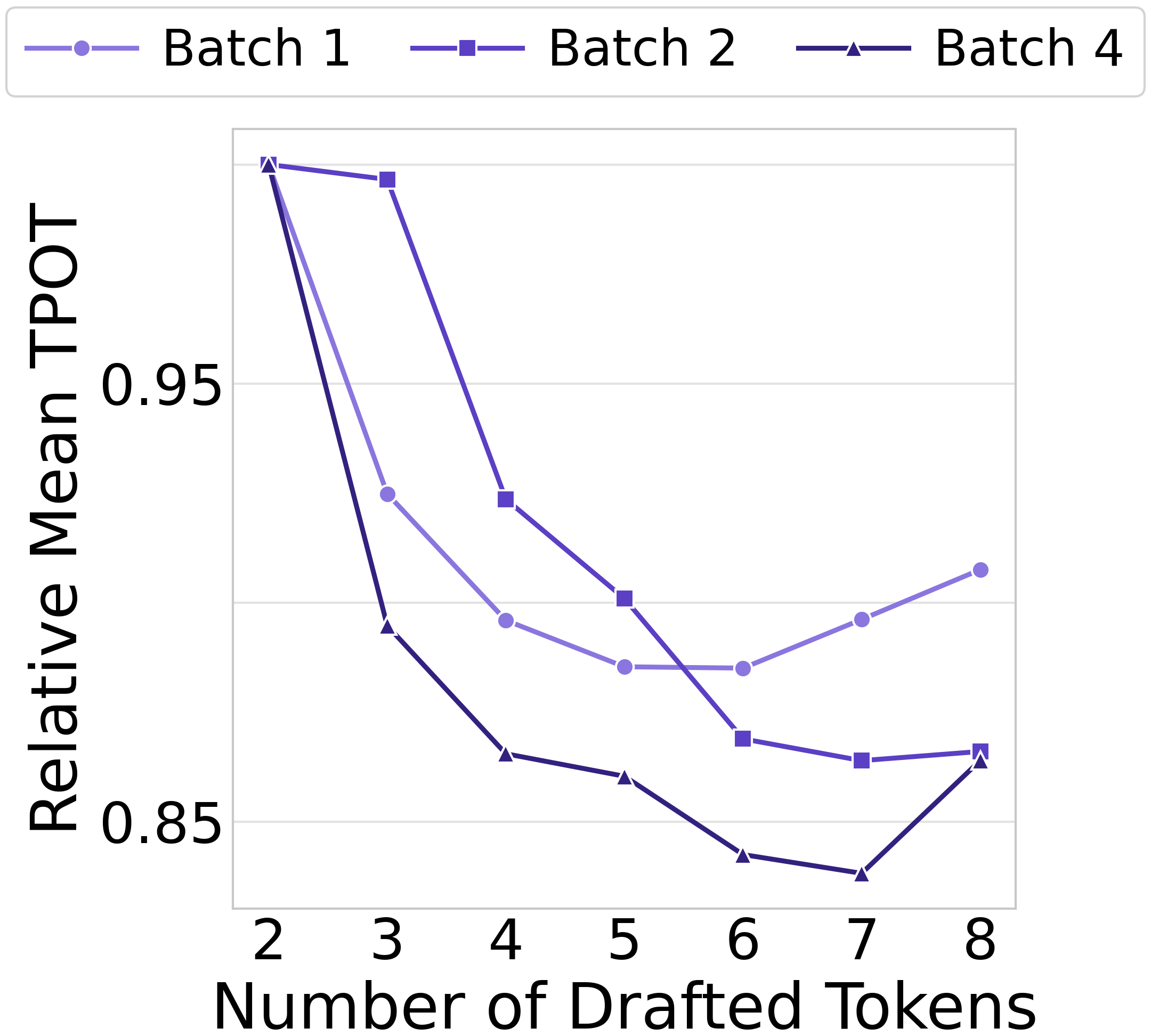}
    \vspace{-8pt}
    \caption{Gemma4 drafting sweep ($K_d$=$2$--$8$, $K_v$=$2$): mean TPOT relative to $K_d=2$. A40, 30\% expert cache.}
    \label{fig:hopt-gemma-drafting-depth-sweep}
    \vspace{-8pt}
  \end{minipage}
\end{figure*}

We next examine why separating drafting and verification
depths matters: does verifying more drafts improve serving,
and can additional drafts provide useful forecasts without
deeper verification? We evaluate both models on the A40
with a 30\% expert cache, prefetching enabled, and batch
sizes 1, 2, and 4. The Qwen3.5 sweeps use the same
20-request subset of the 50 requests in the main evaluation.
With $K_v=2$ at batch size 1, H-OPT accepts 72.4\% of
submitted drafts for Qwen3.5 and 70.4\% for Gemma4.

\paragraph{Verification depth.}
We first vary $K_v$ from 1 to 4 while setting $K_d=K_v$,
so every draft is submitted for verification.
Figures~\ref{fig:hopt-verification-depth-sweep}
and~\ref{fig:hopt-gemma-verification-depth-sweep} report mean TPOT
relative to $K_d=K_v=1$ at each batch size.
Increasing depth from one to two reduces TPOT by
10.9\%, 6.2\%, and 0.4\% for Qwen3.5, and by
13.0\%, 11.0\%, and 20.1\% for Gemma4, at batch
sizes 1, 2, and 4, respectively.

However, further increases do not consistently improve
latency. For Qwen3.5, a third draft reduces TPOT by
0.7\% and 3.3\% at batch sizes 1 and 4, but increases
it by 1.6\% at batch size 2. For Gemma4, the lowest
TPOT occurs at depth three for batch sizes 1 and 2,
and at depth two for batch size 4. Verifying four
drafts is slower than verifying two in every setting
for both models. We therefore use $K_v=2$ as a common
default: it remains within 3.5\% of the lowest measured
TPOT for Qwen3.5 and 1.8\% for Gemma4 across batch sizes.
These results show that extending drafting and verification
together does not reliably translate a longer continuation
into faster serving.

\paragraph{Drafting depth.}
We then fix $K_v=2$ and vary $K_d$ from 2 to 8, using
the additional drafts only for forecasting.
Figures~\ref{fig:hopt-depth-sweep}
and~\ref{fig:hopt-gemma-drafting-depth-sweep} report mean TPOT
relative to $K_d=K_v=2$. Every tested drafting depth
above two reduces TPOT at all three batch sizes for
both models. At $K_d=6$, the reductions are
9.6\%, 11.8\%, and 13.6\% for Qwen3.5, and
11.5\%, 13.1\%, and 15.7\% for Gemma4, at batch
sizes 1, 2, and 4, respectively. Qwen3.5's expert-cache
hit rates also increase, from 83.4\% to 87.2\%,
75.0\% to 79.5\%, and 63.1\% to 68.9\%.
Because verification depth remains unchanged, these
improvements demonstrate the value of extending the
forecast beyond the tokens submitted to the target.

The best drafting depth varies with model and batch size,
but six drafts remain within 2.4\% of the lowest measured
TPOT for Qwen3.5 and 0.6\% for Gemma4. We retain
$K_d=6$ as the common default to capture most of the
observed benefit with less drafting work. Together,
the sweeps show that drafting beyond verification
improves serving across both architectures, whereas
verifying a longer prefix provides inconsistent benefits.

%% file: sections/eval_nextuse_v1.tex
\subsection{Retention Benefits without Prefetching}
\label{sec:eval-eviction}

The preceding results include both retention and
prefetching benefits. To examine performance without
prefetching, we repeat the Qwen3.5 batch-size sweep on
the A40 with prefetching disabled in all systems, using
the same 50 requests and a 30\% expert cache. Drafting,
verification, prediction, and eviction settings remain
unchanged, and experts are loaded only on demand.
Each system retains its predictor, so this comparison
measures prediction and retention together rather than eviction alone.

\begin{figure}[t]
  \centering
  \begin{minipage}[t]{\columnwidth}
    \vspace{0pt}
    \centering
    \subfigure[Mean TPOT (ms)]{%
      \includegraphics[width=0.48\linewidth]{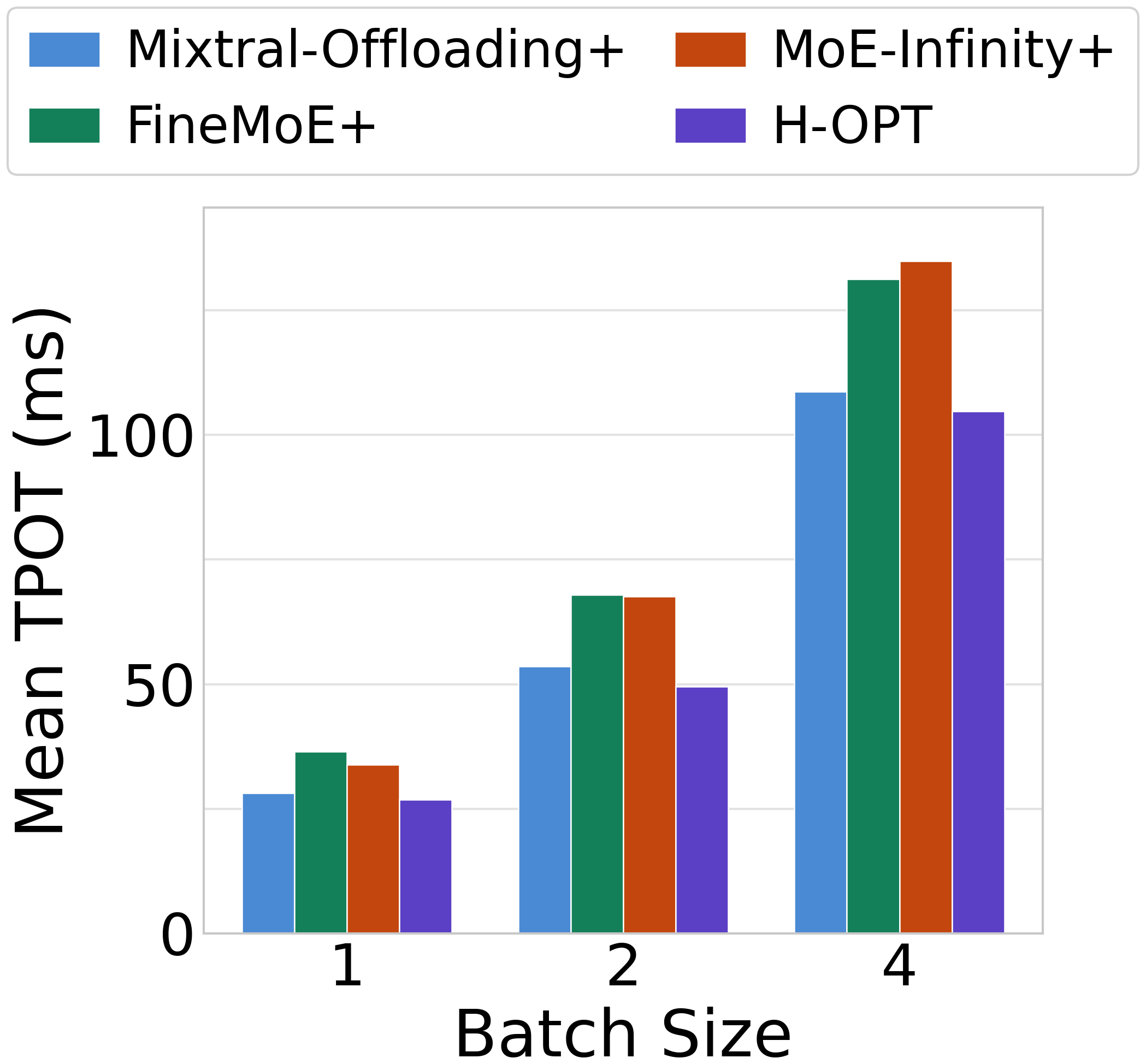}%
      \vspace{-8pt}%
      \label{fig:hopt-qwen-a40-no-prefetch-tpot}%
    }\hfill
    \subfigure[Expert hit rate]{%
      \includegraphics[width=0.48\linewidth]{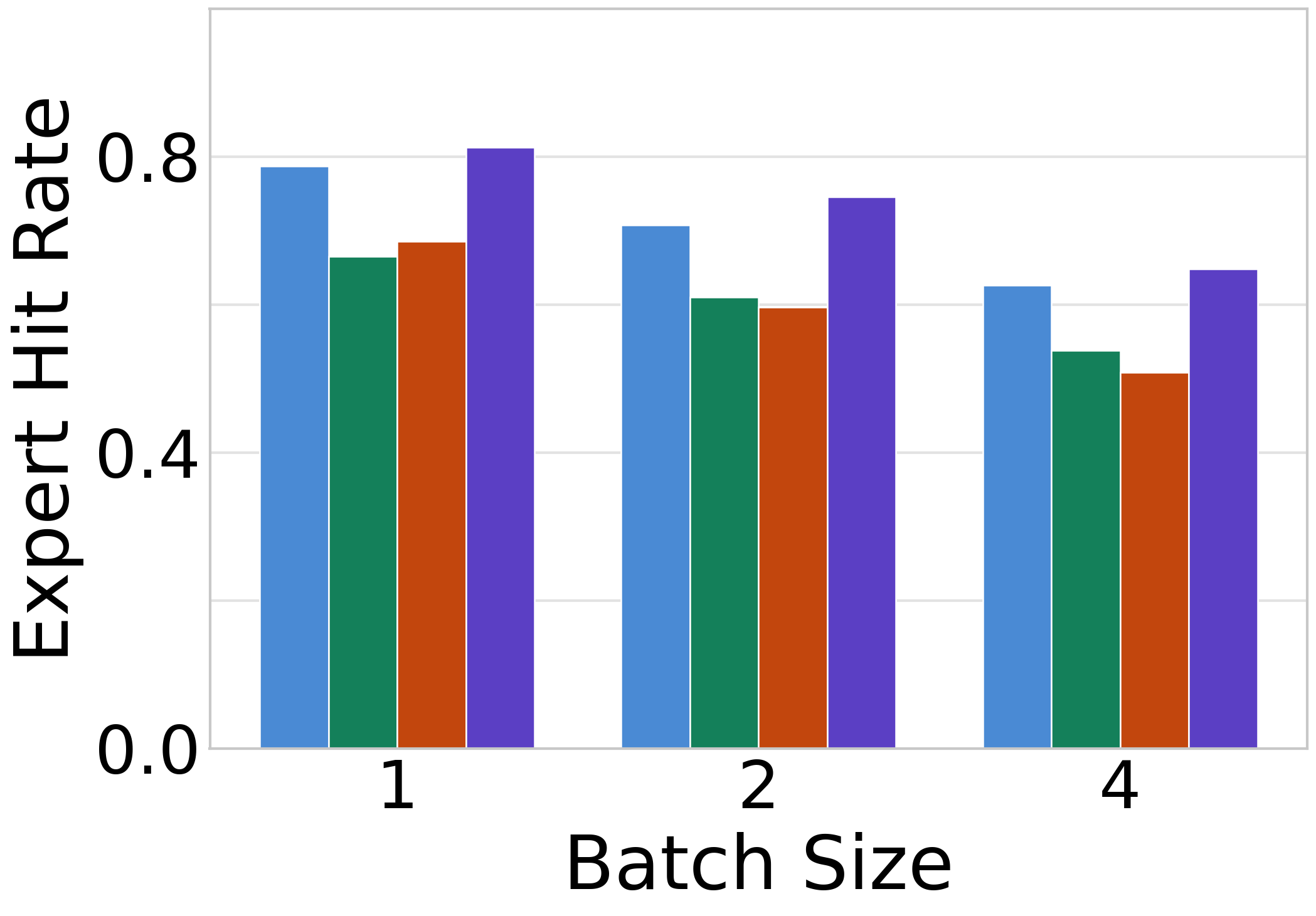}%
      \vspace{-8pt}%
      \label{fig:hopt-qwen-a40-no-prefetch-hit-rate}%
    }
    \vspace{-8pt}
    \caption{Mean TPOT and expert-cache hit rate
      with prefetching
      disabled in all systems: Qwen3.5 on the A40,
      30\% expert cache.}
    \label{fig:hopt-qwen-a40-no-prefetch}
    \vspace{-8pt}
  \end{minipage}
\end{figure}

Figures~\ref{fig:hopt-qwen-a40-no-prefetch-tpot}
and~\ref{fig:hopt-qwen-a40-no-prefetch-hit-rate}
show that H-OPT achieves
the lowest mean TPOT and highest hit rate at all three
batch sizes. Its hit rates reach 81.2\%, 74.6\%, and
64.8\%, exceeding the per-layer LRU-based Mixtral-Offloading+
by 2.5, 3.9, and 2.2 percentage points at batch sizes
1, 2, and 4, respectively. The corresponding TPOT
reductions are 4.8\%, 7.6\%, and 3.7\% relative to
Mixtral-Offloading+, the fastest baseline throughout
this experiment. These results complement the oracle
replays in Section~\ref{sec:motivation}: learned
future-access information improves retention beyond
recency, with enough latency benefit to offset drafting
and forecasting costs at every tested batch size.

Prefetching nevertheless contributes to the complete
system's performance. Relative to H-OPT with prefetching,
disabling it lowers hit rate by 4.7--6.2 percentage
points and increases TPOT by 10.4--11.0\% across the
three batch sizes. Thus, H-OPT's advantage persists
with demand-only transfers, and prefetching further reduces latency.

%% file: sections/eval_forecast_v2.tex
\subsection{Forecast Accuracy and Replacement Benefit}

\begin{figure*}[t]
  \centering
  \begin{minipage}[t]{0.32\textwidth}
    \vspace{0pt}
    \centering
    \includegraphics[width=\linewidth]{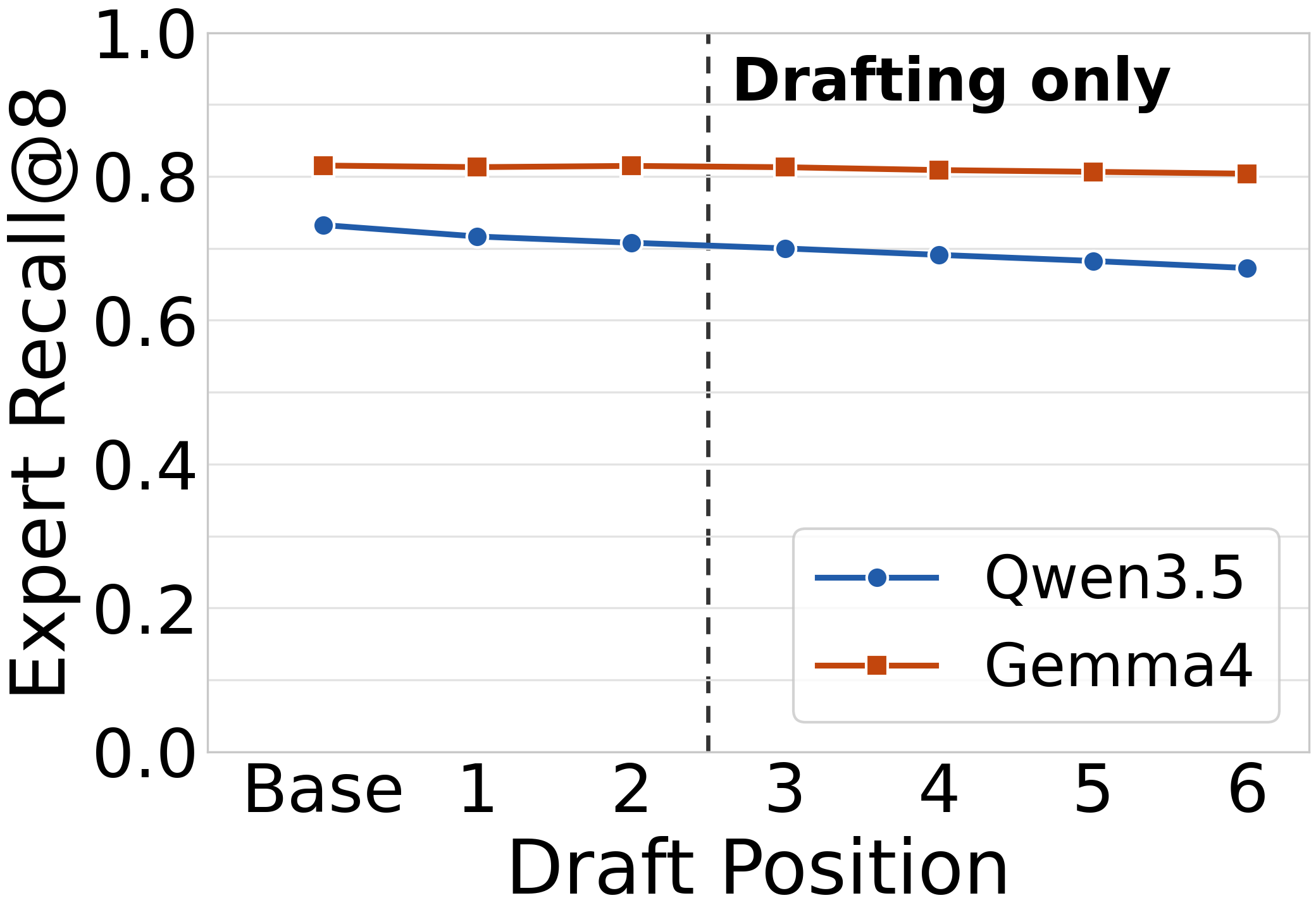}
    \vspace{-8pt}
    \caption{Forecaster recall@8: base token and drafts 1--6, accepted or rejected.}
    \label{fig:hopt-predictor-recall}
    \vspace{-8pt}
  \end{minipage}\hspace{0.04\textwidth}%
  \begin{minipage}[t]{0.64\textwidth}
    \vspace{0pt}
    \centering
    \subfigure[Mean TPOT (ms).]{%
      \IfFileExists{figures/tpot-mean-ms-ci95__qwen3p5-35b-a3b__a40__cache-size-sweep_5-40pct_bs2.png}{%
        \includegraphics[width=0.48\linewidth]{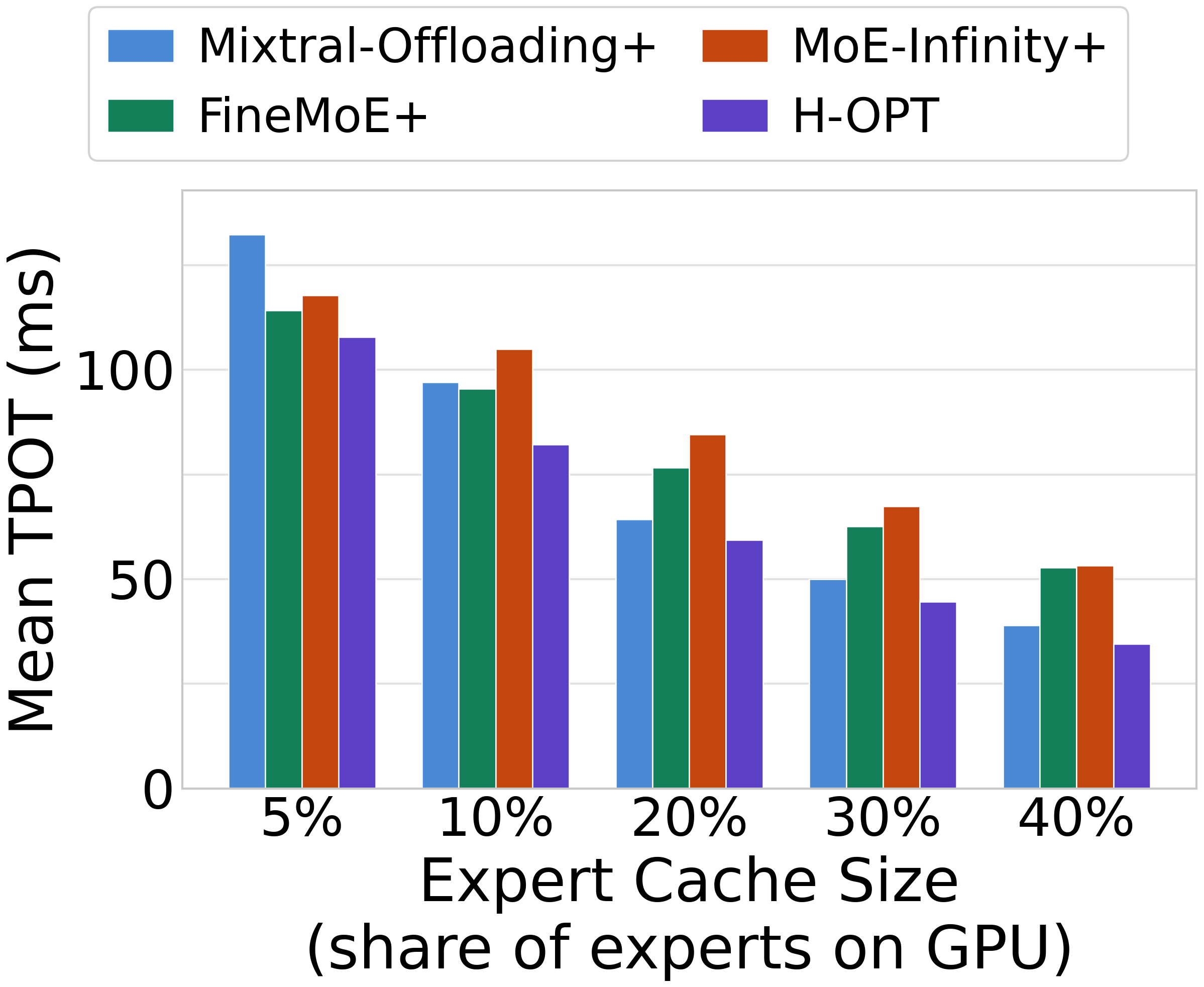}%
      }{%
        \fbox{\parbox[c][1.2in][c]{\dimexpr0.48\linewidth-2\fboxsep-2\fboxrule\relax}{\centering\textbf{To be generated}}}%
      }%
    }\hfill
    \subfigure[Expert hit rate.]{%
      \IfFileExists{figures/expert-hit-rate__qwen3p5-35b-a3b__a40__cache-size-sweep_5-40pct_bs2.png}{%
        \includegraphics[width=0.48\linewidth]{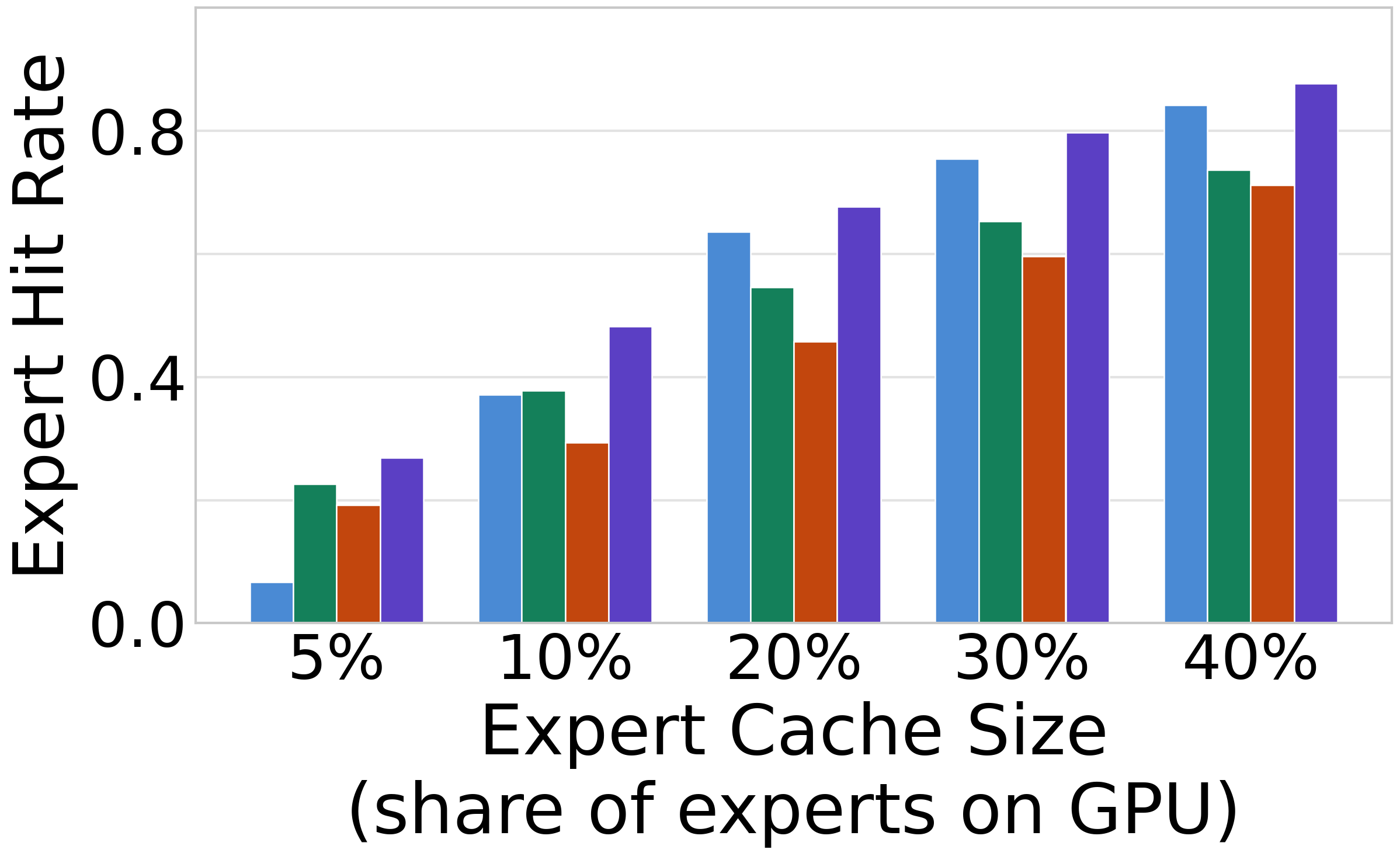}%
      }{%
        \fbox{\parbox[c][1.2in][c]{\dimexpr0.48\linewidth-2\fboxsep-2\fboxrule\relax}{\centering\textbf{To be generated}}}%
      }%
    }
    \vspace{-8pt}
    \caption{Mean TPOT and expert hit rate for Qwen3.5 on the A40 at batch size 2, with expert-cache capacities from 5\% to 40\%.}
    \label{fig:hopt-qwen-a40-cache}
    \vspace{-8pt}
  \end{minipage}
\end{figure*}

\paragraph{Prediction beyond the verified prefix.}
We first examine whether drafts beyond the verification
prefix provide useful predictions of target expert selections.
Figure~\ref{fig:hopt-predictor-recall} reports recall@8 on requests unseen during
training: the fraction of the target router's eight selected
experts included in the forecaster's top eight predictions,
averaged across layers and samples, including accepted
and rejected drafts. At the base token and draft positions
2 and 6, recall is 73.2\%, 70.8\%, and 67.3\% for Qwen3.5,
and 80.7\%, 80.5\%, and 79.3\% for Gemma4. Thus, predictions
retain useful accuracy beyond the two-token verification
prefix.
Recall measures routing accuracy along drafts, not the final output sequence.

\paragraph{Recovering finite-lookahead benefits.}
We next examine how much of the retention benefit from
perfect lookahead can be recovered using learned predictions.
We follow the fixed-trace replay procedure in Section~2.2,
with $K_v=2$ and prefetching disabled. Tables~1 and~3
use non-overlapping request sets.
Learned H-OPT applies the tiered eviction policy in
Section~\ref{sec:hopt-eviction} to predictions from six drafts.
Perfect H-OPT instead uses actual accesses over $H$ target
steps with the finite-horizon next-use policy defined in
Section~\ref{sec:motivation-oracle}.

\begin{table}[t]
  \centering
  \caption{Qwen3.5 hit rates at 30\% / 10\% cache capacity ($K_v=2$, no prefetching). LRU uses a per-layer cache; others use a global cache. $H$ counts target steps from the upcoming verification pass.}
  \label{tab:hopt-oracle-opportunity}
  \small
  \setlength{\tabcolsep}{4pt}
  \resizebox{\columnwidth}{!}{%
  \begin{tabular}{lccc}
    \hline
    \textbf{Policy} & \textbf{Batch size 1} & \textbf{Batch size 2} & \textbf{Batch size 4} \\
    \hline
    LRU, per-layer cache & 0.778 / 0.499 & 0.705 / 0.379 & 0.623 / 0.248 \\
    Perfect H-OPT, $H=1$ & 0.791 / 0.501 & 0.712 / 0.385 & 0.624 / 0.247 \\
    Perfect H-OPT, $H=2$ & 0.800 / 0.545 & 0.735 / 0.466 & 0.678 / 0.345 \\
    Perfect H-OPT, $H=3$ & 0.805 / 0.568 & 0.749 / 0.492 & 0.701 / 0.345 \\
    Learned H-OPT, 6 drafts & 0.805 / 0.551 & 0.744 / 0.450 & 0.667 / 0.306 \\
    \hline
    OPT & 0.907 / 0.690 & 0.864 / 0.585 & 0.805 / 0.413 \\
    \hline
  \end{tabular}
  }
  \vspace{-12pt}
\end{table}

Table~\ref{tab:hopt-oracle-opportunity} shows that Learned H-OPT improves over per-layer LRU in
all six settings, increasing hit rate by 2.7--4.4 percentage
points at 30\% cache capacity and 5.2--7.1 points at 10\%.
It recovers approximately 56--100\% of perfect three-step
lookahead's improvement over per-layer LRU, remaining
at most 4.2 points below that oracle. Even perfect three-step
lookahead trails full-future OPT by 6.8--12.2 points,
leaving opportunity beyond the forecast horizon.
Section~5.6 examines whether the online
savings offset forecasting costs.

%% file: sections/eval_runtimecost_v2.tex
\subsection{Runtime Costs and Prefetching Benefits}
\label{sec:hopt-runtime}
\label{sec:hopt-overhead}

We test whether cache-management savings recover the costs
of drafting and forecasting.

We run sequential ablations on Qwen3.5 on the A40 with
a 30\% expert cache and a 16-request subset of the
50 held-out requests used in the main sweeps.
All configurations use the same total cache capacity
and verify two draft tokens ($K_v=2$),
so the cost of drafting and verifying this prefix is
shared. Starting from per-layer LRU without forecasting or
prefetching, we (1) add the forecaster, (2) extend drafting
from two to six tokens, (3) enable H-OPT's tiered eviction
on a shared cache (Section~\ref{sec:hopt-eviction}), and
(4) enable budgeted prefetching (Section~\ref{sec:hopt-prefetch}).
Forecasts are
computed but ignored until tiered eviction is enabled.
Each contribution is the paired TPOT difference
between successive configurations.

The forecaster changes mean TPOT by $+0.20$, $-0.04$,
and $+0.30$\,ms at batch sizes 1, 2, and 4. Extending
drafting from two to six tokens, including forecasting
over the longer horizon, produces little measured
change in mean TPOT at batch sizes 1 and 2
($-0.17$ and $-0.61$\,ms); at batch size 4, the observed
mean increase is 1.23\,ms. Additional drafting still consumes computation,
even when overlap hides its incremental latency at lower
batch sizes.

However, the cache-management savings exceed these
costs. Switching from per-layer LRU to H-OPT's tiered eviction
on a shared cache reduces TPOT by 1.66, 4.25, and 9.22\,ms at
batch sizes 1, 2, and 4. Adding prefetching on top of tiered eviction further
reduces TPOT by 3.59, 6.71, and 10.36\,ms. Full H-OPT therefore
reduces mean TPOT by 18.2\%, 20.8\%, and 16.5\% relative to the
per-layer LRU speculative baseline in this experiment.
Prefetching contributes most of the saving at all three batch sizes.

%% file: sections/eval_sensitivity_v1.tex
\subsection{Cache Sensitivity}
\label{sec:hopt-operating-conditions}
\label{sec:hopt-gpu-pressure}

We test H-OPT's benefits across cache capacities.

We vary expert-cache capacity from 5\% to 40\% of routed
expert weights (3.0--24.0\,GiB), keeping the KV cache fixed.
All runs use Qwen3.5 on the A40 at batch size 2 with the
same 50 requests as Section~\ref{sec:eval-end-to-end}.
Figure~\ref{fig:hopt-qwen-a40-cache} reports mean TPOT
and expert hit rate.

H-OPT achieves the lowest mean TPOT and highest expert
hit rate at all five tested capacities, reducing TPOT by
5.7--13.9\% relative to the fastest baseline in each setting.
The largest latency reduction occurs at 10\% capacity.
H-OPT's hit-rate advantage is 3.5--10.4 percentage points.

%% file: sections/related.tex
\section{Related Work}
\label{sec:related}

\noindent\textbf{Expert prediction without token speculation.}
MoE-Infinity~\cite{xue2025moeinfinity} matches ongoing expert
activations to historical sequence traces to guide expert
retention and prefetching. FineMoE~\cite{yu2026finemoe}
retrieves iteration-level expert maps using semantic and
routing-trajectory information, using the predicted demand
to prioritize both prefetching and cache retention.
ProMoE~\cite{song2025promoe} predicts later-layer expert
selections from intermediate layer inputs to prefetch their
weights before demand. SpecPrefetch~\cite{kong2026specprefetch}
similarly predicts next-layer experts for prefetching,
limiting transfers to profiled overlap windows. These methods
anticipate expert demand without drafting future tokens.

\noindent\textbf{Expert management with speculative decoding.}
SP-MoE~\cite{chen2025spmoe} applies target routers to draft-layer
representations to predict experts needed during verification, while
retaining LRU eviction. MoE-SpeQ~\cite{wang2025moespeq} uses a
quantized target model to draft tokens and predict which experts their
verification will require, allowing expert weights to be prefetched
during drafting. Its Specter revision~\cite{wang2026specter}, released
concurrently with our work, ranks prefetch candidates by activation
counts across drafted tokens.
MoE-SpAc~\cite{li2026moespac}
uses expert activation counts observed in
previous target verification passes to estimate demand
for the next pass, guiding both prefetching and eviction.
H-OPT combines forecaster-derived expert-selection ranks and predicted next-use order
for eviction and separates drafting depth from verification depth,
extending the access horizon without adding the corresponding target
verification work.

\noindent\textbf{Belady-inspired expert replacement.}
FlashMoE~\cite{kim2026flashmoe} learns replacement decisions from recency and frequency features using oracle-derived supervision. SeqMoE~\cite{wang2026seqmoe}, developed concurrently with our work, recursively predicts future expert activations from routing history and uses discounted activation probabilities for probabilistic Belady replacement. H-OPT shares the goal of exploiting future reuse, but constructs its forecast from drafted continuations and orders residents using forecast ranks and predicted next uses, with an independently controlled drafting depth.

%% file: sections/conc.tex
\section{Conclusion}
\label{sec:conclusion}

H-OPT shows that drafting beyond verification can improve
expert caching in offloaded MoE inference. By separating
drafting and verification depths, it extends the forecast
used for next-use eviction without expanding target
verification work. Combined with asynchronous forecasting
and budgeted prefetching, this design reduces mean TPOT
by 3.3--17.5\% over the fastest baseline across
12 settings. These results demonstrate that draft tokens
can be useful not only for producing output, but also for
deciding which expert weights to retain.

%% file: sections/ai_usage.tex
\section*{AI Usage Disclosure}

We used Claude to assist with coding and figure generation, and ChatGPT to assist with writing and editing the manuscript.

%% file: sections/appendix.tex
\section*{Appendix}

\section{Forecaster and Runtime Settings}
\label{app:implementation-settings}

\subsection{Forecaster Architecture and Training}
\label{app:forecaster-settings}

We detail the architecture and training of the expert forecaster
introduced in Section~\ref{sec:hopt-forecaster}.
Both models use four pre-norm Transformer layers, eight attention
heads, a hidden width of 1,024, a feed-forward width of 4,096,
dropout of 0.1, and learned position embeddings. Each input slot
is linearly projected to the common hidden width. The context
slot contains the last accepted token's top-32 router probabilities
at each target layer; draft slots combine drafter hidden states
with token-conditioned routing priors. Drafter states are
standardized using training-set statistics. The grouped residual
output decoders have a hidden width of 256. Table~\ref{tab:hopt-forecaster-settings} reports
model-specific dimensions and trace counts.

\begin{table}[htbp]
  \centering
  \small
  \setlength{\tabcolsep}{3pt}
  \caption{Forecaster configurations. Output dimensions are positions $\times$ target layers $\times$ experts. Each decoder group covers five target layers.}
  \label{tab:hopt-forecaster-settings}
  \begin{tabular}{@{}lrr@{}}
    \toprule
    Property & Qwen3.5 & Gemma4 \\
    \midrule
    Parameters & 88.7M & 65.8M \\
    Drafter-state width & 2,048 & 1,024 \\
    Training output grid & $9\times40\times256$ & $9\times30\times128$ \\
    Decoder groups & 8 & 6 \\
    Collected requests & 8,518 & 8,607 \\
    Training requests & 5,962 & 6,051 \\
    Selected epoch / epochs run & 41 / 44 & 34 / 37 \\
    \bottomrule
  \end{tabular}
\end{table}

Following the collection procedure in
Section~\ref{sec:hopt-forecaster}, we collect traces at batch
size one with eight drafts per step, recording the base token
and all eight draft positions. We split each Qwen3.5 collection
round by request into 70\% training, 15\% validation, and 15\%
testing. For Gemma4, we collect separate routing traces on the
same prompt sets and preserve Qwen3.5's prompt-level split,
ensuring that prompts held out for Qwen3.5 are also excluded
from Gemma4 training.

We train with binary cross-entropy over expert-selection labels
at each position and target layer, labeling the eight experts
selected by the target router as positive. Supervision covers
all executed target rows, including rejected drafts. We average
the loss over experts and layers, then over valid positions.

Both forecasters use Adam with a constant learning rate of
$3 \times 10^{-4}$, no warm-up or weight decay, and batches of
512 draft chunks. We train for at most 80 epochs, stopping
after three consecutive epochs without improvement in validation
average precision and retaining the checkpoint with the highest
validation average precision.

\subsection{Prefetch Controller}
\label{app:prefetch-controller}

We detail the prefetch-controller settings introduced in
Section~\ref{sec:hopt-prefetch} and used across all models and GPUs.
The default settings are shared across models and GPUs.
For the allowance in Equation~\ref{eq:hopt-budget}, the
safety factor starts at $s=0.95$, which is also its ceiling.
An overrun occurs when the preceding prefetch batch is
still copying when the next layer's routing is known.
That layer issues no prefetch, and
$s\leftarrow\max(0.2,0.8s)$; after a layer-step without
an overrun, $s\leftarrow\min(0.95,s+0.01)$.

The per-layer transfer-window estimate $\widehat W_\ell$
is an exponential moving average with weight 0.1 for
the newest sample.
Samples
use the interval between consecutive layer entries minus
demand-copy time and are collected during decode-only iterations.
A layer needs three samples before issuing prefetches.
The per-expert copy-time estimate $\widehat c$ starts
from the first measured demand copy and uses the same
averaging weight; demand copies are timed approximately
every 32 layer-steps.

\paragraph{Rationale for overrun feedback.}
Prefetch overruns can lengthen the measured layer intervals,
inflating the estimated transfer windows and permitting
still more prefetching when feedback is disabled. Suppressing
new prefetches after an overrun and reducing the safety
factor counteract this effect.

\section{Adaptations to MoE-Infinity and FineMoE}
\label{app:baseline-adaptations}

We detail and evaluate the adaptations to MoE-Infinity and
FineMoE introduced in Section~\ref{sec:eval-setup}: learned expert predictors
and H-OPT's prefetch budget and overrun feedback.
We first compare the learned predictors with the original
prediction techniques, then evaluate the prefetch policies
with the learned predictors held fixed.

\subsection{Expert Prediction}
\label{app:baseline-predictors}

\paragraph{Evaluation setup.}
We evaluate expert prediction on Qwen3.5 using 200 held-out
requests from a 3,000-request collection,
split by request
into 70\% training, 15\% validation, and 15\% testing.
No evaluation request appears in predictor training or in
the original methods' initial history stores. We obtain target
routing traces through greedy autoregressive decoding without
drafting. Recall@8 measures the fraction of the target router's
eight selected experts included in the predictor's top eight.
We evaluate 170,917 decode tokens that have a preceding token
in the same request, using the same prediction-set size for
all methods.

\paragraph{Original prediction techniques.}
MoE-Infinity~\citep{xue2025moeinfinity} matches the current
token's partial expert-activation matrix against a
collection of 1,000 request-level activation matrices
and uses the matched entry to predict the next layer.
For layer zero, we use the preceding token's completed
matrix. FineMoE~\citep{yu2026finemoe} retrieves expert
maps from a store of 1,000 token-embedding/map pairs,
using semantic search for the first
six layers and trajectory matching to predict six layers ahead thereafter.
Both stores are initialized from training requests
and updated online as the 200 evaluation requests are processed
sequentially, following the original systems. We also compare
with a baseline that reuses the preceding token's experts at
the same layer.

\paragraph{Learned replacements.}
Both learned predictors use the previous token's
router probabilities at each layer and preserve
their baseline's original input signal. MoE-Infinity+
also consumes the request's cumulative activation
counts and its matched historical activation profile.
An auxiliary head predicts the request-level activation
profile used by its eviction policy. FineMoE+ also
consumes the next token's input embedding, available
after sampling, and predicts the confidence used by
FineMoE's prefetch-set sizing rule. Each predictor
produces routing scores for all target layers before
the base token executes; serving reuses these scores
for both verification drafts.

Both Qwen3.5 and Gemma4 predictors use two pre-norm
Transformer layers, hidden width 1,024, eight attention
heads, feed-forward width 4,096, and decoder hidden
width 256.
Each decoder group covers five target layers,
giving eight groups for Qwen3.5 and six for Gemma4.
Training traces use eight drafts per target step; we retain
only accepted and bonus rows from the 2,100 training
requests.
We train with soft cross-entropy against the target router's
renormalized top-32 probabilities, using AdamW with a learning
rate of $3 \times 10^{-4}$ and a batch size of 1,024.
Training runs for at most 30 epochs and stops after three
consecutive epochs without improvement in validation loss.
These settings differ from those of H-OPT's multi-position
forecaster (Appendix~\ref{app:forecaster-settings}).

\begin{figure}[htbp]
  \centering
  \includegraphics[width=0.8\columnwidth]{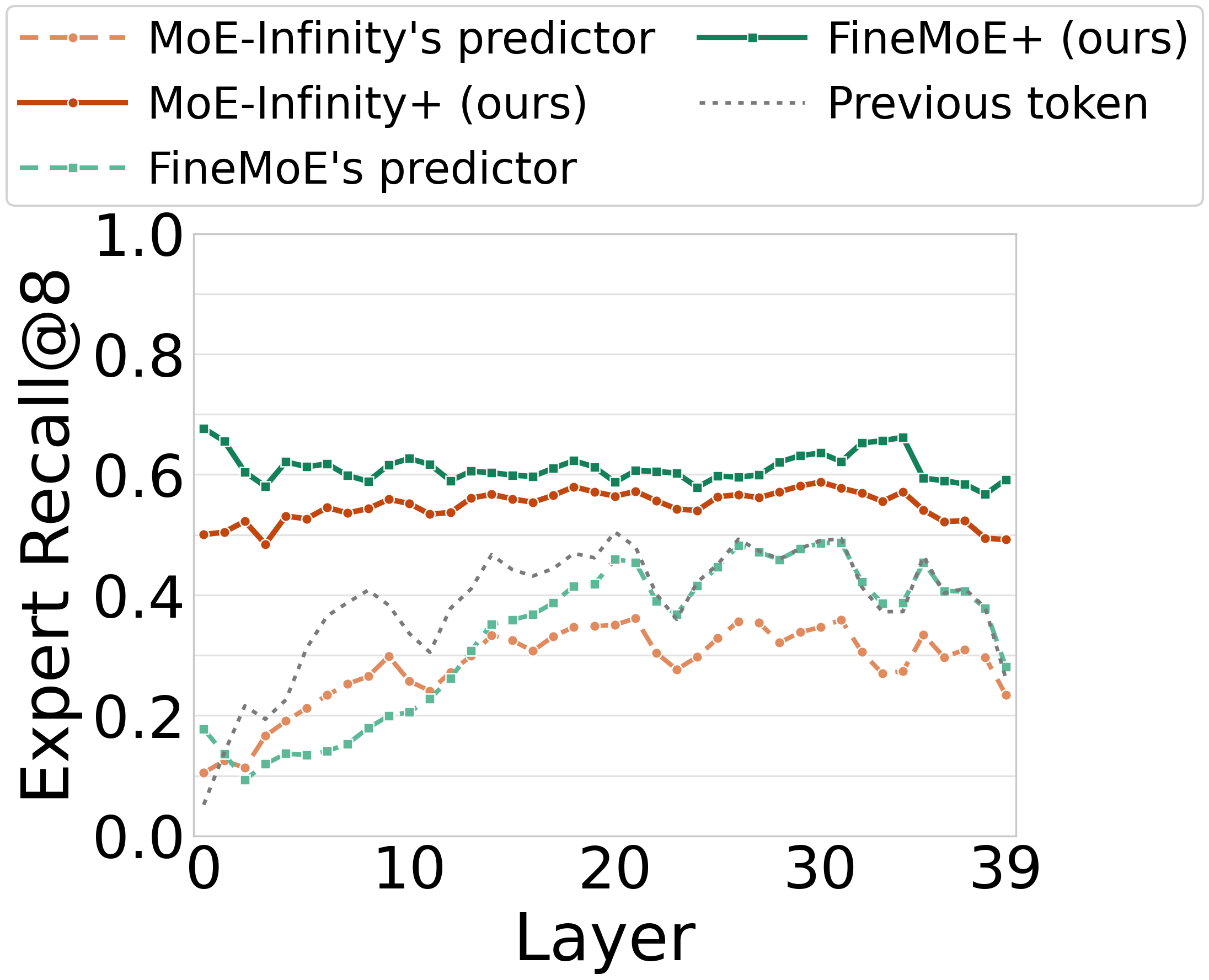}
  \vspace{-8pt}
  \caption{Expert recall@8 on held-out Qwen3.5 requests, with online updates to the original predictors' history stores.}
  \label{fig:baseline-predictor-recall}
  \vspace{-8pt}
\end{figure}

With online history updates, MoE-Infinity and FineMoE achieve recall@8
of 0.283 and 0.332, respectively. Their learned replacements achieve
0.547 and 0.611, improving recall by 26.4 and 27.9 percentage
points. Both learned predictors outperform their original counterparts
and the previous-token baseline (0.385 overall) at every layer
(Figure~\ref{fig:baseline-predictor-recall}).

\subsection{Prefetch Policy Comparison}
\label{app:baseline-prefetch-budgets}

We examine whether replacing each baseline's original
prefetch policy with H-OPT's transfer budget and overrun
feedback improves serving performance. For each baseline,
we hold the learned predictor and decode eviction policy
fixed. For FineMoE+, adopting H-OPT's controller also
removes the original policy's suppression of prefetching
on demand misses. All runs use Qwen3.5 on the A40 with
a 30\% expert cache, the same 50 requests as the main
evaluation, and two verified drafts per target step,
at batch sizes 1, 2, and 4.

\begin{figure}[t]
  \centering
  \begin{minipage}[t]{0.32\textwidth}
    \vspace{0pt}
    \centering
    \includegraphics[width=\linewidth]{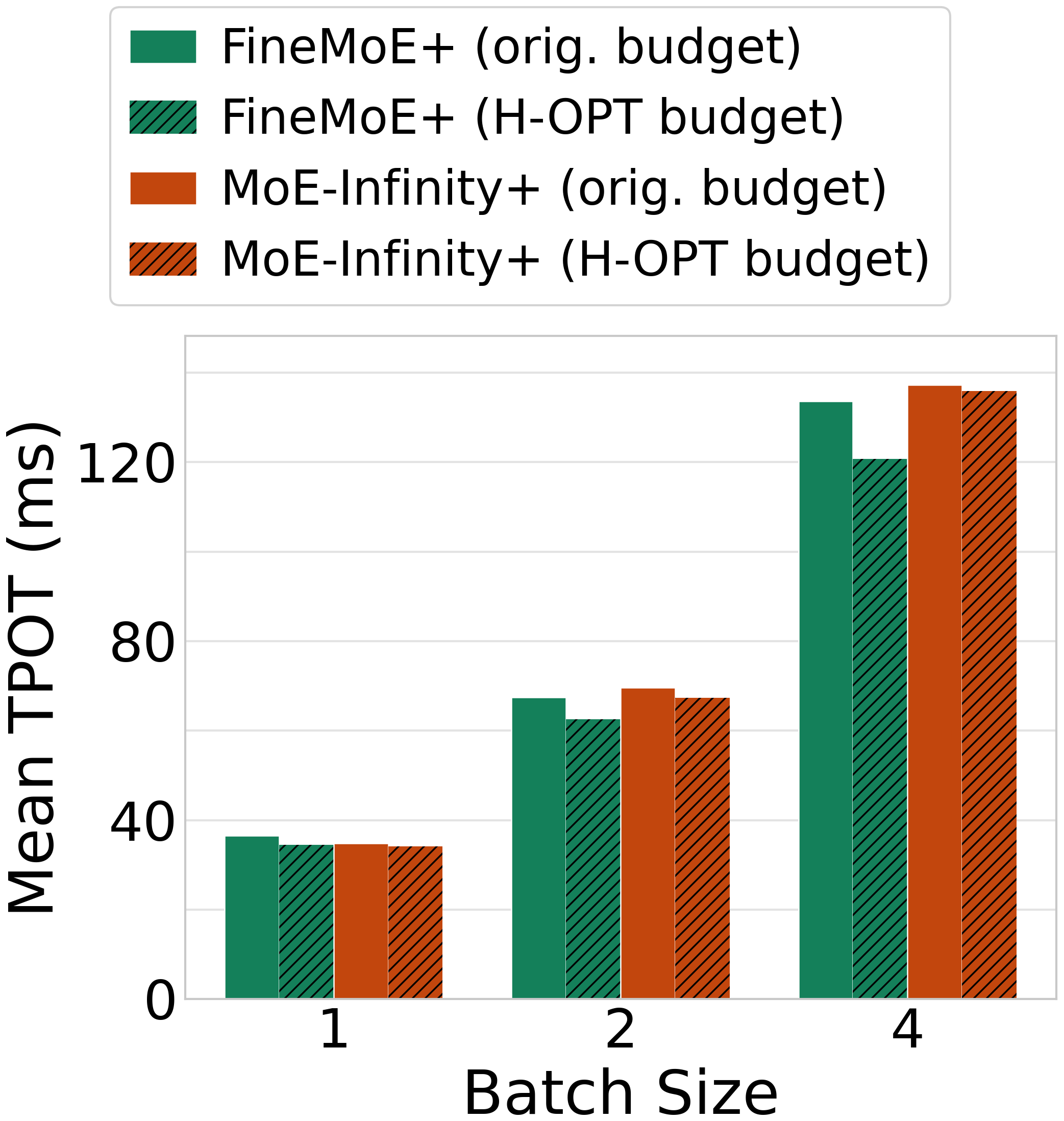}
    \vspace{-8pt}
    \caption{Mean TPOT under original prefetch policies and H-OPT's controller, with learned predictors retained. Qwen3.5 on the A40, 30\% expert cache.}
    \label{fig:baseline-prefetch-budgets}
    \vspace{-8pt}
  \end{minipage}
\end{figure}

Figure~\ref{fig:baseline-prefetch-budgets} shows that H-OPT's
controller reduces mean TPOT in all six comparisons. Relative to the
original prefetch policies, TPOT falls by 5.6\%, 7.2\%, and 9.7\% for
FineMoE+, and by 1.9\%, 3.2\%, and 1.0\% for MoE-Infinity+, at batch
sizes 1, 2, and 4, respectively.  These results support adopting the
prefetch controller to strengthen both baselines in the main evaluation.

%% file: dsnl.bib
@misc{sharegpt,
  author       = {anon8231489123},
  title        = {{ShareGPT\_Vicuna\_unfiltered}},
  year         = {2023},
  publisher    = {Hugging Face},
  howpublished = {\url{https://huggingface.co/datasets/anon8231489123/ShareGPT_Vicuna_unfiltered}},
  note         = {Accessed: 2026-01-01}
}

@misc{vllm_github,
  author       = {{vLLM Project}},
  title        = {{vLLM}: A High-Throughput and Memory-Efficient Inference and Serving Engine for {LLMs}},
  year         = {2023},
  howpublished = {\url{https://github.com/vllm-project/vllm}},
  note         = {GitHub repository. Accessed: 2026-10-15}
}

@misc{eliseev2023offloading,
  author        = {Eliseev, Artyom and Mazur, Denis},
  title         = {Fast Inference of Mixture-of-Experts Language Models with Offloading},
  year          = {2023},
  eprint        = {2312.17238},
  archivePrefix = {arXiv},
  url           = {https://arxiv.org/abs/2312.17238}
}

@misc{kamahori2025fiddler,
  author        = {Kamahori, Keisuke and Tang, Tian and Gu, Yile and Zhu, Kan and Kasikci, Baris},
  title         = {{Fiddler}: {CPU-GPU} Orchestration for Fast Inference of Mixture-of-Experts Models},
  year          = {2025},
  eprint        = {2402.07033},
  archivePrefix = {arXiv},
  url           = {https://arxiv.org/abs/2402.07033v3}
}

@misc{song2025promoe,
  author        = {Song, Xiaoniu and Zhong, Zihang and Chen, Rong and Chen, Haibo},
  title         = {{ProMoE}: Fast {MoE}-Based {LLM} Serving Using Proactive Caching},
  year          = {2025},
  eprint        = {2410.22134},
  archivePrefix = {arXiv},
  url           = {https://arxiv.org/abs/2410.22134v3}
}

@inproceedings{yu2026finemoe,
  author    = {Yu, Hanfei and Cui, Xingqi and Zhang, Hong and Wang, Hao and Wang, Hao},
  title     = {Taming Latency-Memory Trade-Off in {MoE}-Based {LLM} Serving via Fine-Grained Expert Offloading},
  booktitle = {Proceedings of the 21st European Conference on Computer Systems (EuroSys)},
  year      = {2026},
  doi       = {10.1145/3767295.3769319},
  url       = {https://intellisys.haow.us/assets/pdf/Hanfei_FineMoE_EuroSys26.pdf}
}

@inproceedings{zhao2024wildchat,
  author    = {Zhao, Wenting and Ren, Xiang and Hessel, Jack and Cardie, Claire and Choi, Yejin and Deng, Yuntian},
  title     = {{WildChat}: 1M {ChatGPT} Interaction Logs in the Wild},
  booktitle = {International Conference on Learning Representations (ICLR)},
  year      = {2024},
  url       = {https://openreview.net/forum?id=Bl8u7ZRlbM}
}

@misc{iamtarun_python_code_instructions,
  author       = {{iamtarun}},
  title        = {{Python Code Instructions 18k Alpaca}},
  year         = {2023},
  howpublished = {\url{https://huggingface.co/datasets/iamtarun/python_code_instructions_18k_alpaca}},
  note         = {Hugging Face dataset. Accessed: 2026-10-15}
}

@inproceedings{leviathan2023speculative,
  author    = {Leviathan, Yaniv and Kalman, Matan and Matias, Yossi},
  title     = {Fast Inference from Transformers via Speculative Decoding},
  booktitle = {Proceedings of the 40th International Conference on Machine Learning},
  series    = {Proceedings of Machine Learning Research},
  volume    = {202},
  pages     = {19274--19286},
  year      = {2023},
  publisher = {PMLR},
  url       = {https://proceedings.mlr.press/v202/leviathan23a.html}
}

@misc{chen2025spmoe,
  author        = {Chen, Liangkun and Wen, Zijian and Wu, Tian and Zhang, Xiaoxi and Wu, Chuan},
  title         = {{SP-MoE}: Speculative Decoding and Prefetching for Accelerating {MoE}-based Model Inference},
  year          = {2025},
  eprint        = {2510.10302},
  archivePrefix = {arXiv},
  primaryClass  = {cs.DC},
  url           = {https://arxiv.org/abs/2510.10302}
}

@misc{kong2026specprefetch,
  author        = {Kong, Jinwei and Meng, Runqi and Wang, Fanyi and Qiu, Wentao and Hu, Haotian and Zhou, Yongjian and Ge, Zhenhua},
  title         = {{SpecPrefetch}: Parameter-Efficient Expert Prefetching for Sparse {MoE} Foundation Models},
  year          = {2026},
  howpublished  = {arXiv preprint arXiv:2607.24787v1},
  eprint        = {2607.24787v1},
  archivePrefix = {arXiv},
  primaryClass  = {cs.AI},
  url           = {https://arxiv.org/abs/2607.24787v1}
}


%% file: hopt.bib
@inproceedings{shazeer2017moe,
  author = {Shazeer, Noam and Mirhoseini, Azalia and Maziarz, Krzysztof and Davis, Andy and Le, Quoc and Hinton, Geoffrey and Dean, Jeff},
  title = {Outrageously Large Neural Networks: The Sparsely-Gated Mixture-of-Experts Layer},
  booktitle = {International Conference on Learning Representations},
  year = {2017},
  url = {https://arxiv.org/abs/1701.06538}
}

@misc{xue2025moeinfinity,
  author = {Xue, Leyang and Fu, Yao and Lu, Zhan and Sun, Chuanhao and Mai, Luo and Marina, Mahesh},
  title = {{MoE-Infinity}: Efficient {MoE} Inference on Personal Machines with Sparsity-Aware Expert Cache},
  year = {2025},
  howpublished = {arXiv preprint arXiv:2401.14361v3},
  url = {https://arxiv.org/abs/2401.14361v3}
}

@misc{wang2025moespeq,
  author = {Wang, Wenfeng and Liu, Jiacheng and Hou, Xiaofeng
            and Xia, Xinfeng and Tang, Peng and Zhang, Mingxuan
            and Li, Chao and Guo, Minyi},
  title = {{MoE-SpeQ}: Speculative Quantized Decoding with
           Proactive Expert Prefetching and Offloading
           for Mixture-of-Experts},
  year = {2025},
  howpublished = {arXiv preprint arXiv:2511.14102v1},
  url = {https://arxiv.org/abs/2511.14102v1},
  note = {Version 1, November 18, 2025}
}

@misc{wang2026specter,
  author = {Wang, Wenfeng and Hou, Xiaofeng and Xia, Xinfeng and Wang, Xinkai and Zhang, Mingxuan and Tang, Peng and Liu, Jiacheng and Li, Chao},
  title = {{Specter}: Fast {MoE} Inference via Quantization-Enabled Multi-Step Speculative Offloading},
  year = {2026},
  howpublished = {arXiv preprint arXiv:2511.14102v2},
  note = {Revised October 20, 2026; Originally introduced as MoE-SpeQ},
  url = {https://arxiv.org/abs/2511.14102v2}
}

@misc{anthropic2025multiagent,
  author = {{Anthropic}},
  title = {How We Built Our Multi-Agent Research System},
  year = {2025},
  howpublished = {Anthropic Engineering},
  month = jun,
  url = {https://www.anthropic.com/research/multi-agent-research-system},
  note = {Published June 13, 2025; accessed October 21, 2026}
}

@article{belady1966replacement,
  author = {Belady, L. A.},
  title = {A Study of Replacement Algorithms for a Virtual-Storage Computer},
  journal = {IBM Systems Journal},
  volume = {5},
  number = {2},
  pages = {78--101},
  year = {1966},
  doi = {10.1147/sj.52.0078}
}

@misc{wang2026seqmoe,
  author = {Wang, Zihan and Wang, Yuqi and Gong, Lei and Tang, Cheng and Lou, Wenqi and Wang, Teng and Wang, Chao and Zhou, Xuehai},
  title = {{SeqMoE}: Toward Full-Load Performance via Predictive and Graph-Compatible {MoE} Offloading},
  year = {2026},
  howpublished = {arXiv preprint arXiv:2609.12978v1},
  url = {https://arxiv.org/abs/2609.12978v1}
}

@inproceedings{kwon2023vllm,
  author = {Kwon, Woosuk and Li, Zhuohan and Zhuang, Siyuan and Sheng, Ying and Zheng, Lianmin and Yu, Cody Hao and Gonzalez, Joseph E. and Zhang, Hao and Stoica, Ion},
  title = {Efficient Memory Management for Large Language Model Serving with {PagedAttention}},
  booktitle = {Proceedings of the 29th Symposium on Operating Systems Principles},
  pages = {611--626},
  year = {2023},
  doi = {10.1145/3600006.3613165},
  url = {https://arxiv.org/abs/2309.06180}
}

@misc{qwen2026qwen35,
  author = {{Qwen Team}},
  title = {{Qwen3.5-35B-A3B}},
  year = {2026},
  howpublished = {Hugging Face model card},
  url = {https://huggingface.co/Qwen/Qwen3.5-35B-A3B},
  note = {Accessed October 21, 2026}
}

@misc{gemma2026gemma4,
  author = {{Gemma Team, Google DeepMind}},
  title = {{Gemma-4-26B-A4B-IT}},
  year = {2026},
  howpublished = {Hugging Face model card},
  url = {https://huggingface.co/google/gemma-4-26B-A4B-it},
  note = {Accessed October 21, 2026}
}


%% file: related_added_refs.bib
@misc{kim2026flashmoe,
  author = {Kim, Byeongju and Lee, Jungwan and Han, Donghyeon and Yoo, Hoi-Jun and Kim, Sangyeob},
  title = {{FlashMoE}: Reducing {SSD I/O} Bottlenecks via {ML}-Based Cache Replacement for Mixture-of-Experts Inference on Edge Devices},
  year = {2026},
  howpublished = {arXiv preprint arXiv:2601.17063v2},
  url = {https://arxiv.org/abs/2601.17063v2}
}

@misc{li2026moespac,
  author = {Li, Shuhuai and Lin, Jianghao and Ge, Dongdong and Ye, Yinyu},
  title = {{MoE-SpAc}: Efficient {MoE} Inference Based on Speculative Activation Utility in Heterogeneous Edge Scenarios},
  year = {2026},
  howpublished = {arXiv preprint arXiv:2603.09983v1},
  url = {https://arxiv.org/abs/2603.09983v1}
}
